\documentclass[11pt,reqno]{amsart}
\usepackage[margin=1in]{geometry}
\usepackage{amsmath,amssymb,amsthm,xcolor,cite}
\usepackage{dsfont}
\let\mathbb\mathds
\usepackage{microtype,graphicx}
\usepackage[hidelinks]{hyperref}

\numberwithin{equation}{section}

\allowdisplaybreaks
\newtheorem{theorem}{Theorem}[section]
\newtheorem{proposition}[theorem]{Proposition}

\newtheorem{corollary}[theorem]{Corollary}
\newtheorem{assumption}[theorem]{Assumption}

\newcommand{\gap}{\operatorname{gap}}
\newcommand{\cgap}{\operatorname{c-gap}}
\newcommand{\ngap}{\operatorname{n-gap}}
\newcommand{\norm}[1]{\lVert #1\rVert}
\newcommand{\spec}{\operatorname{spec}}
\newcommand{\Ind}{\operatorname{Ind}}

\renewcommand{\Re}{\operatorname{Re}}
\renewcommand{\Im}{\operatorname{Im}}

\newcommand{\ket}[1]{\left\vert #1 \right\rangle}
\newcommand{\braket}[2]{\left\langle #1 , #2\right\rangle}

\title{The neutral gap and topological triviality  of \\ the Laughlin state on a thin torus }

	\author[M.~Lemm]{Marius Lemm}
	\address{\textnormal{(Marius Lemm)} Department of Mathematics, University of T\"ubingen, 72076 T\"ubingen, Germany.} 
    \email{marius.lemm@uni-tuebingen.de}

	\author[B.~Nachtergaele]{Bruno Nachtergaele} 
	\address{\textnormal{(Bruno Nachtergaele)} Department of Mathematics	and Center for Quantum Mathematics and Physics, University of California,  Davis, CA  95616-8633, USA}
    \email{bnachtergaele@ucdavis.edu}
    
	\author[S.~Schraven]{Severin Schraven}
	\address{\textnormal{(Severin Schraven)} Department of Mathematics, TU M\"{u}nchen, 85747 Garching, Germany}
    \email{severin.schraven@cit.tum.de}
	
	\author[S.~Warzel]{Simone Warzel}
	\address{\textnormal{(Simone Warzel)}  Departments of Mathematics and Physics, TU M\"{u}nchen, 85747 Garching, Germany and Munich Center for Quantum Science and Technology, 80799 M\"unchen, Germany}
    \email{simone.warzel@tum.de}
	
	\author[A.~Young]{Amanda Young}
	\address{\textnormal{(Amanda Young)} Department of Mathematics, University of Illinois Urbana-Champaign, Urbana, IL 61801, USA}
    \email{ayoung86@illinois.edu}

\date{}

\begin{document}
\begin{abstract}
We study the Haldane pseudopotential  at filling $1/3$  on a thin torus.  We prove that the Laughlin states in the maximal filling sector quasi-adiabatically connect to those of the commuting reference Hamiltonian 
$\sum_x(n_{x-1}+n_{x}+n_{x+1}-1)^2$.  Each Laughlin state is thus connected to a topologically trivial period-three product ground state
without closing the neutral gap.
The proof introduces a chemical potential shift which reduces the global ground state degeneracy and enables the use of the gap-stability machinery. As a byproduct, we also obtain rigorous bounds on the Yrast line  for excess particle number.
The stability argument extends to yield the neutral gap and topological triviality of the ground states of a broader class of pair-creation Hamiltonians with exponentially decaying tails, which are not necessarily frustration-free. 
\end{abstract}

\maketitle

\section{Introduction}
\label{sec:motivation}

\subsection{The Haldane gap problem and the cylinder Hamiltonian}

Haldane pseudopotentials provide parent Hamiltonians for the Laughlin
states of the fractional quantum Hall effect~\cite{Haldane,Laughlin}. In a given two-dimensional geometry such as the plane, the pseudopotentials are built from two-body point interactions projected onto the lowest Landau level, which arise as a scaling limit from a short-ranged interaction in a large magnetic field \cite{SY}.
The spectral gaps of the Haldane pseudopotentials characterize both the incompressibility of the fractional Hall liquid and the energy cost of excitations. The existence of a gap is an essential assumption of proofs of fractional quantum Hall conductance \cite{hastings:2015,bachmann:2018b,BSSW26,drouot:2026}.

To formulate the gap problem concretely, we consider the simplest fermionic
pseudopotential, whose densest
zero modes have filling $1/3$ in the cylinder geometry. Abbreviating the cylinder radius  $R = \ell_B /\alpha $ with  $\ell_B$ the magnetic length and $ \alpha > 0 $ a dimensionless parameter, the lowest Landau 
level in the Landau gauge is spanned by the following orthonormal orbitals,
\begin{equation}\label{eq:orbi}
 \varphi_x(\Re z , \Im z )\propto e^{\mathrm i x \Im z /R}
       \exp\!\left[-\frac12\left(\frac{\Re z}{\ell_B}-x\alpha\right)^2\right],
\end{equation}
where $ x\in\mathbb Z$ labels momentum along the cylinder and 
$z \in \mathbb{C} $, with
$\Re z \in\mathbb R$ the coordinate along the cylinder axis
and $\Im z \in\mathbb R/(2\pi R\mathbb Z)$ the radial coordinate. The corresponding fermionic 
creation and annihilation operators satisfy
\[
 \{c_x,c_y\}=0,\qquad \{c_x,c_y^*\}=\delta_{x y}\mathbf1,
 \qquad \textnormal{and we set } n_{x} =c_x^*c_x.
\]
In the same gauge as in~\eqref{eq:orbi}, the $N$-particle Laughlin state at filling $1/3$ is,
up to normalization~\cite{JLS}
\begin{equation}\label{eq:Laughlin}
 \Psi_N(z_1,\ldots,z_N)
 \propto\prod_{1\le i<j\le N}
       \bigl(e^{z_i/R}-e^{z_j/R}\bigr)^3
       \exp\!\left[-\sum_{i=1}^N\frac{(\Re z_i)^2}{2\ell_B^2}\right].
\end{equation}
Its analytic factor is periodic around the cylinder and vanishes to
third order when two particles coincide.  The associated Fock-space
vector is annihilated by all operators
\begin{align}\label{def:Bs}
  B_{\alpha,s} = \sum_{k \in \mathbb{N}_s} &f_\alpha(k) \  c_{s-k} c_{s+k} , \quad  s \in \tfrac12\mathbb Z ,  \\
 \mbox{with} \quad \mathbb{N}_s = \begin{cases} 
\mathbb{N} &  s \in \mathbb{Z} \\
\tfrac{1}{2}  \left(2\mathbb{N} -1\right) , & s \not\in \mathbb{Z} , 
\end{cases} &\quad \mbox{and} \quad f_\alpha(k) = \begin{cases}
        \ k \ \exp\left[-\alpha^2 \left(k^2-1\right)\right] , & k \in \mathbb{Z} , \\[1ex]
       2  k \ \exp\left[-\alpha^2 \left(k^2-\tfrac{1}{4}\right) \right] ,  & k \not\in \mathbb{Z} . 
    \end{cases}  \notag 
\end{align}
The corresponding energy operator is the $ 1/3 $-pseudopotential~\cite{Haldane,LPT,NWY}
\begin{align}
 \label{eq:cylinder-H}
 H_{\alpha} = \ &   \epsilon_\alpha \  \sum_{x \in \mathbb{Z}} \left( B_{\alpha,x}^* B_{\alpha,x} + w_\alpha \ B_{\alpha,x+\frac{1}{2}}^* B_{\alpha,x+\frac{1}{2}}\right) , \\
  & \qquad \mbox{with}\quad \epsilon_\alpha = \  16 \alpha^2 e^{-2\alpha^2 } \quad\mbox{and}\quad w_\alpha = \tfrac{1}{4} e^{ 3\alpha^2/2} .  \notag 
\end{align}
In comparison to~\cite{NWY,WYB}, we have pulled out a common factor from the operators $ B_{\alpha,s} $, resulting in the global energy scale $ \epsilon_\alpha $ and the weight $ w_\alpha $ of the half-integer contribution. 
The operator series in~\eqref{def:Bs} converges in norm; the infinite sum over $ x $ in~\eqref{eq:cylinder-H}
is understood as the formal cylinder Hamiltonian.

To properly formulate a finite-volume bulk result, we therefore consider a finite-volume version of~\eqref{eq:cylinder-H} corresponding to periodic boundary conditions, i.e., a torus geometry. This is done by restricting orbital labels $ x $ to
$\Lambda_L=\mathbb Z/L\mathbb Z$, with $L=3M_L$ and $ M_L \in \mathbb{N} $ denoting the maximal particle number in the ground-state space.  The corresponding Hilbert space and
particle-number sectors are
\[
 \mathcal H_L=\bigoplus_{N=0}^L\bigwedge^N\mathbb C^L,
 \qquad \mathcal H_{L,N}=\ker(\mathcal N-N\mathbf1) ,  \qquad \mathcal N=\sum_{x\in\Lambda_L}n_{x} .
\]
We choose the following ordering of the occupation basis 
$|\eta\rangle=(c_1^*)^{\eta(1)}\cdots
(c_{L}^*)^{\eta(L)}|0\rangle$ labeled by $ \eta \in \{0,1\}^{\Lambda_L} $ with $ | 0 \rangle $ the unique $ \mathcal{N} = 0 $ vacuum state.

In the torus geometry,  all integer
indices in~\eqref{def:Bs} are interpreted modulo $ L $, i.e.\ $ [s\pm k] = (s \pm k) \mkern-5mu \mod L $. This is equivalent to restricting the $ k $-sum in \eqref{def:Bs} to $ 0< k \leq L $ and replacing $ f_\alpha(k) $ by 
\[
f_\alpha^{(L)}(k) = \sum_{j=0}^\infty f_\alpha(k+jL) , \quad \mbox{such that}\quad  B_{\alpha,s}^{(L)} = \sum_{\substack{ k \in \mathbb{N}_s \\ k \leq L}} f_\alpha^{(L)}(k)\  c_{[s-k] } c_{[s+k]} . 
\]
The resulting torus Hamiltonian is~\cite{HR,LPT}
\begin{equation}
 H_{\alpha,L}
 = \epsilon_\alpha \ \sum_{x\in \Lambda_L} \left(\big( B_{\alpha,x}^{(L)} \big)^* B_{\alpha,x}^{(L)} + w_\alpha \ \big(B_{\alpha,x+\frac{1}{2}}^{(L)}\big)^* B_{\alpha,x+\frac{1}{2}}^{(L)}\right)  .
 \label{eq:H}
\end{equation}
Every term conserves particle number $ \mathcal N $.  We keep the circumference fixed
and sufficiently small, which means $\alpha$ is fixed and sufficiently large, while letting $L$ grow.  Thus the uniformity
proved below concerns the long, thin torus geometry.

The frustration-free Hamiltonians~\eqref{eq:cylinder-H} or \eqref{eq:H} have the $ 1/3 $-Laughlin state~\eqref{eq:Laughlin} or its periodic analogue in its kernel \cite{HR,Fremling2015,LNWY}. Other $ N$-particle zero-energy states correspond to translates or less densely packed situations, cf.~\cite{Estienne2013Matrix,schraven2026fractional}.
The central spectral question concerns the excited states of~\eqref{eq:H}: is their
energy separated from the zero-energy space by a positive constant
independent of the size $ L $ of the torus?

\subsection{Expected spectrum, charge gap, and neutral gap}

At filling $1/3$, the expected bulk spectrum on the torus consists of
exactly three zero-energy Laughlin states and a positive excitation spectrum
separated from them uniformly in $L$.  In the thin-torus limit $\alpha\to \infty$, the three ground states approach the three translates of the occupation pattern $100100\cdots$, which form the three Tao-Thouless states \cite{TaoThouless1983}.  Below
this filling there are additional zero modes, describing quasiholes;
above it, adding particles costs energy.  Consequently, one must
distinguish excitations within a fixed particle-number sector from a
change in particle number. To do so, let
\[
 E_{\alpha,L}(N)=\min\operatorname{spec}
               (H_{\alpha,L}|_{\mathcal H_{L,N}})
\]
stand for the ground state energy of~\eqref{eq:H} in the $N$-particle sector, $\mathcal{H}_{L,N}$. The charge gap at maximal filling $M_L=L/3$ is
\begin{equation}
 \cgap(\alpha,L)
 =E_{\alpha,L}(M_L+1)+E_{\alpha,L}(M_L-1)-2E_{\alpha,L}(M_L).
 \label{eq:intro-charge-gap}
\end{equation}
This is the total change in energy from adding and removing particles at fixed magnetic flux. (Note that the difference in \eqref{eq:intro-charge-gap} is unchanged
by adding a chemical-potential term linear in $\mathcal N$.)  For~\eqref{eq:H}, $E_{\alpha,L}(M_L)=E_{\alpha,L}(M_L-1)=0$, since the Laughlin state and quasi-hole states have zero energy, and so the charge gap reduces to
$E_{\alpha,L}(M_L+1)$. 

The neutral gap is instead the energy of the first excitation orthogonal
to the ground-state space in the $1/3$-filled sector $\mathcal{H}_{L,M_L}$:
\begin{equation}
 \ngap(\alpha,L)
 =\inf_{\substack{\psi\in\mathcal H_{L,M_L},\ \norm\psi=1\\
             \psi\perp\ker(H_{\alpha,L}|_{\mathcal H_{L,M_L}})}}
       \langle\psi,H_{\alpha,L}\psi\rangle.
 \label{eq:intro-neutral-gap}
\end{equation}

Our main result concerns the neutral gap as well as the nature of the ground states.
\begin{theorem}[Uniform neutral gap]
\label{thm:main}
For a torus geometry, at maximal and commensurate filling $ M_L = L/3 \in \mathbb{N} $, there are constants $ \sqrt{2 \ln 2} \leq \alpha_0<\infty$ and $0<C<\infty$
such that, for $\alpha\ge\alpha_0$ and
 $L\ge 12$:
 \begin{enumerate}
     \item[(i)] the ground-state degeneracy is exactly three and the neutral gap is bounded below, 
\begin{equation}
 \ngap(\alpha,L)
    \ge\frac{\epsilon_\alpha}{20}  . 
\end{equation}
\item[(ii)] there exists a quasi-local unitary which transforms the three Tao-Thouless states into the three $ 1/3 $-filled ground states.
\item[(iii)] beyond maximal filling, the ground state energy grows at least linearly with the number of excess particles $\nu=N-M_L$,
\begin{equation}\label{eq:yrast}
   \left(48-Ce^{-2\alpha^2}\right) \alpha^2 e^{-2\alpha^2}\nu\leq   E_{\alpha,L}(M_L+\nu)
\leq \left(48+Ce^{-2\alpha^2}\right) \alpha^2 e^{-2\alpha^2}\nu
\end{equation}
for any $1\leq \nu< \frac{L}{6}- 1$.
 \end{enumerate}
\end{theorem}

 The lower bound for the neutral gap in the theorem
is positive for each fixed $\alpha\ge\alpha_0$ and independent of $L$;
its explicit dependence on $\alpha$ retains the energy normalization
of \eqref{eq:H}. As proved in \cite{LNWY}, any lower bound on the neutral gap directly extends to the charge gap on  commensurate system sizes  $L=9\ell$ with $\ell\in\mathbb N$, $\ell\ge3$. The lower bound in \eqref{eq:yrast} holds for all $\nu\leq 2L/3$.

\subsection{Discussion}
 Deriving a non-vanishing spectral gap for any Haldane pseudopotential had long been known as the Haldane FQHS gap conjecture.  Theorem \ref{thm:main} addresses this in the thin torus regime for the physically most relevant neutral gap. Prior to 2026, the rigorous work concerned  deriving spectral gaps for finite-range truncation of the series defining the pair operators $ B_{\alpha,s} $ in
\eqref{eq:cylinder-H}. The first such work was \cite{NWY} which established the gap in the related 
thin-cylinder regime, where again  $ \alpha $ is large.  Improved thin-torus
gap bounds for the truncated models were obtained in~\cite{WYT}, while bulk and edge excitations
were separated in a related bosonic model in~\cite{WYB}.

The status of the conjecture changed substantially with the advent of  AI-assisted mathematics research. In particular, on  October 6, 2026, a solution of the Haldane gap conjecture in the spherical geometry was released by OpenAI \cite{OpenAIgap} through a different approach that is based on squaring the Hamiltonian and normal ordering. Further recent work \cite{scheer2026hierarchy,gao2026improving} then tackled the gap problem by SDP relaxations and finite particle number criteria based on them \cite{liu:2026}. 
We found the present proof of the neutral gap, which uses a comparison argument and was suggested by AI, on August 6, 2026. Our proof is quite different from \cite{OpenAIgap,scheer2026hierarchy,gao2026improving,kim:2026} in a few key ways:

\begin{itemize}
\item We study the thin-torus limit and our argument is fundamentally tied to $\alpha$ being large, which means it concerns an essentially one-dimensional problem. 

    \item We prove the gap by a stability argument relative to a classical Tao-Thouless Hamiltonian with product ground states. The argument is very short \textit{if} one takes the well-developed stability-of-the-gap machinery \cite{BHM,MZ,nachtergaele:2022,nachtergaele:2018} as a modular black-box input. We refer to this machinery as the Bravyi-Hastings-Michalakis (BHM) strategy. We review its key aspects in Section \ref{sec:formbound} for the benefit of the interested reader. We carry out the analysis for the system of spinless fermions on the torus without resorting to a Jordan-Wigner transformation to obtain an equivalent spin chain. The BHM strategy for proving spectral gap stability has been adapted to lattice fermion systems in \cite{nachtergaele:2018} and we will implicitly rely on the results of that work, which allows the proofs to proceed in perfect analogy with the spin systems case. Further stability results for lattice fermions assume that the unperturbed Hamiltonian is quadratic (quasi-free) \cite{hastings2019stability, koma2020stability,de2019persistence,teufel2026local} and therefore, they do not directly apply. Since the perturbation is performed around a Hamiltonian with product ground states, it should also be possible to adapt other stability approaches such as \cite{del2021lie,yarotsky2006ground,Yarotskii2006PirogovSinai}. Stability techniques in general continue to be improved \cite{capel:2026}.

  The stability machinery also supplies a quasilocal dipole-symmetry-preserving spectral flow that quasi-adiabatically connects each Laughlin state to an explicit and topologically trivial product state, namely the  Tao-Thouless state with occupation pattern $100100100\ldots$ up to a shift. Hence, our proof also establishes the topological triviality of Laughlin states in the thin torus regime.
          \item The proof also provides asymptotically matching upper and lower bounds \eqref{eq:yrast} on the ground state energies for excess particle numbers $1\leq \nu<\frac{L}{6}-1 $, i.e., in the regime between third- and half-filling. This is known as the \textit{Yrast line} in the physics literature. (More precisely, ours is the particle-number version of the Yrast line.)  Our proof of the lower bound applies to the full particle-number range, i.e., $\nu\leq \frac{2L}{3}$. The upper bound is restricted to half-filling, but beyond this, one can derive different upper bounds by using particle-hole symmetry.

\end{itemize}
It is an interesting question how the spectral flow we derive is related to the  ``squeezing'' operations used to construct the Laughlin states from Tao-Thouless states \cite{schraven2026fractional}.

\subsection{Comparison with a gapped auxiliary Hamiltonian}\label{sec:comparison}
Our proof of Theorem \ref{thm:main} begins by comparing $H_{\alpha,L}$ with a Hamiltonian $T_{\alpha,L}$ defined by adjusting the coefficients in \eqref{eq:H}.  Restricting to $\alpha \geq \sqrt{2 \ln 2} $ ensures $w_\alpha \ge 2 $, in which case 
\begin{align}
 H_{\alpha,L}\ge & \ \frac{\epsilon_\alpha}{2} \ T_{\alpha,L},
 \quad \ker H_{\alpha,L}=\ker T_{\alpha,L} \nonumber\\
 \mbox{where} & \quad  T_{\alpha,L} :=\sum_{x\in \Lambda_L } \left( 2 \ \big( B_{\alpha,x}^{(L)} \big)^* B_{\alpha,x}^{(L)} + 4 \ \big(B_{\alpha,x+\frac{1}{2}}^{(L)}\big)^* B_{\alpha,x+\frac{1}{2}}^{(L)} \right)\label{comparisonHamiltonian} .
\end{align}
The equality of kernels is essential for comparing gaps.  Both 
Hamiltonians $ H_{\alpha, L} $ and $ T_{\alpha,L} $ still have many zero modes at particle numbers lower than maximal filling, $ M_L $.
To apply a local stability theorem on the full occupation space, we
therefore introduce
\begin{equation}\label{KalphaL}
K_{\alpha,L} :=T_{\alpha,L}+3(M_L\mathbb1-\mathcal N). 
\end{equation}

The added term vanishes in the $1/3$-filled sector $\mathcal H_{L,M_L}$.  As $\alpha\to\infty$,
the tails in the series defining $ B_{\alpha,x} $ vanish and, for each fixed $L$,
\begin{equation}\label{Tinfty}
  T_{\infty,L} :=\lim_{\alpha\to\infty}T_{\alpha,L}
   =\sum_{x\in \Lambda_L} \left( 2n_{[x-1]} n_{[x+1]} + 4 n_{[x]}  n_{[x+1]} \right) .   
\end{equation}
The corresponding limit of the auxiliary Hamiltonian is therefore
\[
 K_{\infty,L} := T_{\infty,L}+3(M_L\mathbb1-\mathcal N)
   =\sum_{x\in\Lambda_L}(n_{[x-1]}+n_{[x]}+n_{[x+1]}-\mathbb1)^2.
\]
Since $L=3M_L$ with $M_L\in\mathbb{N}$, the ground state space for this commuting reference Hamiltonian in the entire Fock space is spanned by the three Tao-Thouless states, i.e.
\begin{equation}
    \ker(K_{\infty,L}) = \mathrm{span}\left\{\psi_0,\psi_1, \psi_2\right\}
\end{equation}
where $\psi_i=\tau^i|100100\ldots 100\rangle\in \mathcal{H}_L$ for all $i=0,1,2$, and $\tau$ is the lattice shift by one unit on $\Lambda_L$. Above this ground state, $  K_{\infty,L}  $ has a spectral gap of two for every $L\in3\mathbb N$ with $L\geq6$.

\begin{figure}[ht]
\includegraphics[width=.9\textwidth]{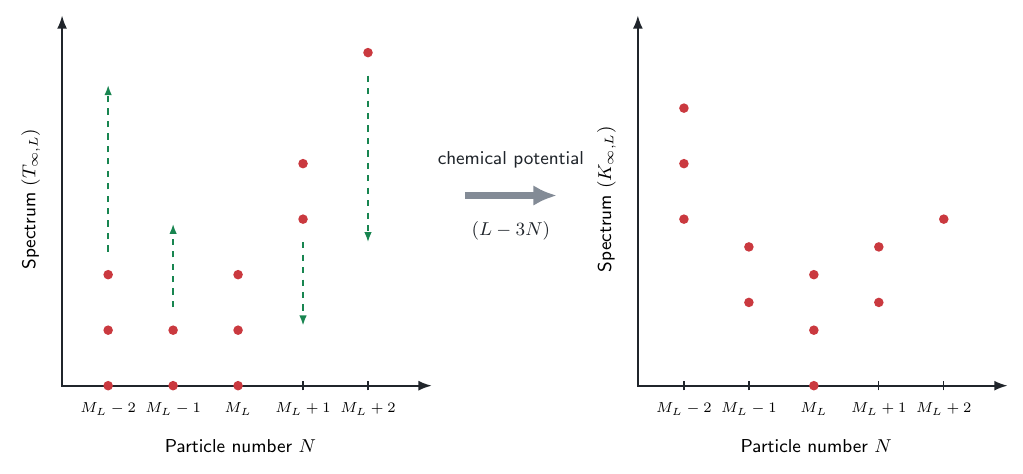}
    \caption{This figure illustrates the effect of the chemical-potential shift. Our stability argument provides a lower bound on the global spectral gap of  $K_{\alpha,L}$. Hence, after we undo the chemical potential shift, we obtain the neutral gap bound and, by a similar argument, the linearly growing bound \eqref{eq:yrast} on the Yrast line.
 }
    \label{fig:shift}
\end{figure}

The remaining interaction, $ K_{\alpha,L} - K_{\infty,L} $, is small in a norm measuring strength and
spatial decay, even though its total operator norm can grow with $L$.
We use the symmetry-restricted stability argument of~\cite{nachtergaele:2022} to separate the three lowest
levels of $K_{\alpha,L}$ from the rest of its spectrum.  Particle-number
conservation keeps this three-dimensional subspace in $\mathcal H_{L,M_L}$. 
The three exact Laughlin zero modes then identify these zero-energy levels with the ground states of $ K_{\alpha,L} $, so that $K_{\alpha,L}\geq0$.  Since $K_{\alpha,L}=T_{\alpha,L}$ in the sector of interest,
the comparison gives
\begin{equation}
 \ngap(\alpha,L)
   \ge\frac{\epsilon_\alpha}{2}\gap(K_{\alpha,L})
   \ge\frac{\epsilon_\alpha}{20}
   =\frac45\alpha^2e^{-2\alpha^2}.
 \label{eq:intro-gap-comparison}
\end{equation}
Thus, a gap estimate for an auxiliary Hamiltonian on the full occupation
space yields the desired neutral gap at fixed filling.\\

The proof also shows that $ K_{\alpha,L} $ is quasi-adiabatically connected without closing the gap to the commuting Hamiltonian $ K_{\infty,L} $. This implies that for sufficiently thin tori,  Laughlin states are in a trivial ground-state phase, i.e., equivalent to product states by a quasilocal disentangler.   
In fact, the spectral flow commutes with the dipole unitary, 
\begin{equation}\label{dipole_unitary}
 D_L=\exp\!\left(\frac{2\pi\mathrm i}{L}\sum_{x=1}^L x n_x\right).
\end{equation}
so it maps each of the three Tao--Thouless vectors, which are distinguished by different eigenvalues with respect to $ D_L $, to the three Laughlin ground states with the same dipole label, up to a phase; see the concluding proof in Section~\ref{sec:pseudopotentalapplication} below. This is the essence of the stability argument from~\cite{nachtergaele:2022}, whose adaptation and simplification for the present set-up we review in the next section.

For an application of the stability analysis from~\cite{nachtergaele:2022} to $K_{\alpha,L} $, we first note that the
chemical-potential terms cancel in the difference
$ K_{\alpha,L}-K_{\infty,L} $. 
We then expand the squares and group arising terms by their support, 
\begin{align} \label{difference Kalpha Kinfty0}
\
    K_{\alpha,L}-K_{\infty,L}
 &  = \sum_{x\in \Lambda_L}  \left[ 2 \left( \big( B_{\alpha,x}^{(L)} \big)^* B_{\alpha,x}^{(L)} -  n_{[x-1]} n_{[x+1]}\right)
                  + 4 \left( \big(B_{\alpha,x+\frac{1}{2}}^{(L)}\big)^* B_{\alpha,x+\frac{1}{2}}^{(L)}  - n_{[x]}  n_{[x+1]}\right)\right] \notag \\
                  &  = \sum_{x\in \Lambda_L} \sum_{n\ge 2} v_{\alpha,x}(n) , \\
\mbox{where} \quad v_{\alpha,x}(n) & = \mkern-10mu \sum_{\substack{k,\ell\ge1\\\max\{k,\ell\}=n}}\!\left[2k\ell\,e^{-\alpha^2(k^2+\ell^2-2)}(c_{[x-k]}c_{[x+k]})^*c_{[x-\ell]}c_{[x+\ell]} \right. \notag  \\
 & \mkern50mu \left.+4(2k-1)(2\ell-1)e^{-\alpha^2[k(k-1)+\ell(\ell-1)]}(c_{[x+1-k]}c_{[x+k]})^*c_{[x+1-\ell]}c_{[x+\ell]}\right]\,. \notag
\end{align}
Each of the interaction terms is associated with a fixed $ x $ on the torus $ \Lambda_L $ and its support is bounded by $ 2n +1 $. The $ n $-summation in~\eqref{difference Kalpha Kinfty0} is however unbounded. For the stability analysis, it is natural to regroup the terms such that  their support interval $ [x-n,x+n ] $ (when $ x\pm n $ are interpreted modulo $ L $) is either $ \Lambda_L $ or a strict subset  of $ \Lambda_L  $. The latter is the case for all $ n <\ell_L $ with 
\begin{equation}\label{ell_L}
    \ell_L=\lceil(L-1)/2\rceil\in \mathbb{N} . 
\end{equation} 
Accordingly, we set
\begin{equation}\label{def:Phiappl}
    \Phi^{(\alpha)}_x(n) = \begin{cases}   
    \; v_{\alpha,x}(n) & n \in \{ 2, \dots , \ell_L -1 \} ,\\[1ex]
    \displaystyle \frac{1}{L} \sum_{x \in \Lambda_L} \sum_{n\geq \ell_L } v_{\alpha,x}(n) & n= \ell_L , 
        \end{cases}
\end{equation}
and hence 
\begin{equation}\label{difference Kalpha Kinfty}
     K_{\alpha,L}-K_{\infty,L} = \sum_{x\in \Lambda_L} \sum_{n=2}^{\ell_L}  \Phi^{(\alpha)}_x(n) .  
\end{equation}

We chose to make the last term, which collects the remainder terms supported on the full torus, independent of $ x $. (Some of those remainder terms have a smaller support and could have been accounted for differently, but we refrain from doing this for simplicity.) 
The details of these terms are not important. 
What is important is that $\Phi^{(\alpha)}_{x}(n)$ for each $ n $ is self-adjoint, particle-number and dipole conserving and 
belongs to the even fermionic local algebra $ \mathcal{A}_{[x-n , x+ n ]}^+ $ on the interval  $ [x-n , x+ n ] \subset \Lambda_L $. More generally, for any subvolume $X\subseteq \Lambda_L$ we denote by $\mathcal{A}_X$ the CAR algebra generated by $\{c_x, c_x^*\mid x\in X\}$ and by
\begin{equation}
\mathcal A_X^+=\{A\in\mathcal{A}_X: [A,(-1)^{\mathcal N}]=0\}
\end{equation}
the even subalgebra of $\mathcal A_X$. Moreover, we have the norm bounds
\begin{align}
 \|v_{\alpha, x}(n)\| & \leq 4 \sum_{k\geq 1} k e^{-\alpha^2 (k^2-2)} n e^{-\alpha^2 n^2} + 8 \sum_{k\geq 1} (2k-1)  e^{-\alpha^2k(k-1)}  (2n-1)  e^{-\alpha^2 n(n-1)} \nonumber\\
 & \leq  20 \sum_{k=1}^\infty k e^{-\alpha^2 k(k-1)} n e^{-\alpha^2 n(n-1)} \leq 40 n e^{-\alpha^2 n(n-1)} 
 \label{normv}
\end{align}
for all $ x \in \Lambda_L , n \geq 2$ and $ \alpha > \sqrt{2\ln 2}  $, which implies the corresponding Gaussian norm bound on $  \|\Phi^{(\alpha)}_{x}(n)\| $ for $ n \leq \ell_L -1 $. For the last term, we conclude for all $ \alpha \geq \sqrt{2\ln 2} $:
\begin{equation}\label{v}
 \|\Phi^{(\alpha)}_{x}(\ell_L )\| \leq 40 \sum_{n=\ell_L }^\infty n e^{-\alpha^2 n(n-1)}
 \le 40 (\ell_L+1)  e^{-\alpha^2 \ell_L(\ell_L-1)} . 
\end{equation}  
Here we used $\sum_{k\geq m}k e^{-\alpha^2k(k-1)}\leq(m+\alpha^{-2})e^{-\alpha^2m(m-1)}$ for  $m\geq1$.
In the next section, we present a simplification of the analysis of~\cite{nachtergaele:2022} adapted to the present situation.

\section{Stability analysis}\label{sec:formboundsection}

Our goal is to show that there are constants $\alpha_0\geq  \sqrt{2 \ln 2}$, $0<\gamma_0<2$ and $N_0>0$, so that the Hamiltonian $K_{\alpha,L}$  has three ground states related by translations that are separated by a gap $\gamma\geq\gamma_0$ from its excitation spectrum for all $\alpha>\alpha_0$ and $L=3N$ with $N\geq N_0$. This is achieved via a form bound argument that shows that the gap of $K_{\infty,L}$ remains open under sufficiently small perturbations, which necessarily includes the perturbation $K_{\alpha,L}-K_{\infty,L}$ for $\alpha$ sufficiently large. Our arguments only use the general decay properties of the interaction defining the perturbation rather than the specific interaction itself. As a result, our arguments show that the gap of $K_{\infty,L}$ remains open under a much broader class of perturbations, and we write the result in this context. The application of the general result to $K_{\alpha,L}$ producing Theorem~\ref{thm:main} will be carried out in Section~\ref{sec:pseudopotentalapplication}.

\subsection{Form bound for perturbations of $K_{\infty,L}$}\label{sec:formbound_ssb}

The general perturbations of $K_{\infty,L}$ we consider will be defined on the torus, i.e. modulo $L$. As such, we fix $L=3N \geq 12$ and let $\Lambda_L =[1,L]$ denote the ring of $L$ sites. We consider one-parameter families of Hamiltonians acting on the Hilbert space $\mathcal{H}_L$ of the form:
\begin{equation}\label{generalHamiltonian}
   H_L(s) = K_{\infty,L} +sV_L = \sum_{x=1}^L h_x + s \sum_{x=1}^L \sum_{n= 2}^{\ell_L} \Phi_x(n),
\end{equation}
where $\{h_x\}_{x\in\Lambda}$ is the frustration-free, translation-invariant interaction given by 
\[h_x=(n_{[x-1]} + n_{[x]}  + n_{[x+1]} -1)^2\in\mathcal{A}_{[x-1,x+1]}^+ .  \qquad 
\]
The perturbation terms $ \Phi_x(n) $ are anchored at $ x \in \Lambda_L $ and supported on $ [x-n,x+n ] $ modulo $ L $ considered as a subset of the torus, so we again restrict $ n \leq \ell_L $ from~\eqref{ell_L} and note that $ [x-\ell_L , x+\ell_L] \equiv \Lambda_L $ for all $ x \in \Lambda_L $. Generalizing~\eqref{def:Phiappl}, we impose the following assumptions.
\begin{assumption}[Assumption on the perturbation]
\label{assumptionPhi}
The operators $\Phi_x(n)\in\mathcal A_{[x-n,x+n]}^+$ for $ n \in \{ 2, \dots , \ell_L \} $ are self-adjoint and
covariant under a single lattice translation,
\begin{equation}\label{eq:ass1Phi}
 \Phi_x(n)^*=\Phi_x(n),\qquad
 \tau(\Phi_x(n))=\Phi_{x+1}(n),
\end{equation}
and have at least stretched exponential decay, meaning that there exist $C,a,\theta>0$, so that for all $x\in\Lambda_L$ and $  n \in \{ 2, \dots , \ell_L \}$,
\begin{equation}\label{pert_decay}
\Vert \Phi_x(n)\Vert\leq Ce^{-an^\theta}. 
\end{equation}
\end{assumption}

Our approach for gap stability is based on the following well-known result which, for simplicity, we state here for bounded operators. 
\begin{proposition}\label{thm:generalformbound}
Consider two bounded self-adjoint operators, $H$ and $V$ on a Hilbert space $\mathcal{H}$ such that there are constants $\alpha\geq 0$ and $\beta\in [0,1)$ for which
\begin{equation}\label{formbound0}
|\langle \psi, V\psi\rangle| \leq \alpha \Vert\psi \Vert^2 
+\beta \langle\psi, H\psi\rangle,\quad \forall\,\psi\in\mathcal{H}.
\end{equation}
If $a<b$ are such that $\spec H \cap (a,b) =\emptyset$, then $\spec (H+V) \cap ((1+\beta) a+ \alpha, (1-\beta)b -\alpha) =\emptyset$.
\end{proposition}

This result provides a sufficient condition for a gap in the spectrum of $H$ to remain open under the perturbation $V$. To see how this will be applied to the case at hand, recall that the unperturbed Hamiltonian $H_L(0)=K_{\infty, L}$ has a three-dimensional kernel spanned by the three product
vectors $\psi_0,\psi_1,\psi_2\in \mathcal{H}_{L,M_L}$ where consecutive particles are separated by two empty sites, and their associated states
\[\omega_i:=\langle\psi_i,\cdot\,\psi_i\rangle,\quad i=0,1,2,\] 
are related by one or two lattice site translations. The interaction terms $\{h_x\}_{x\in\Lambda_L}$ are mutually commuting, and it is easy to calculate that
\[
\gap(H_L(0)) := \inf(\spec(H_L(0))\setminus\{0\}) = 2,
\]
and so the spectral gap we consider for Proposition~\ref{thm:generalformbound} is $(a,b)=(0,2).$ We note that this gap depends on the choice of periodic boundary conditions, and that the gap would be one for the model with open boundary conditions.

It is well known that energies of $H_L(s)$ are continuous functions of $s$ (when ordered from least to greatest). However, for the general class of perturbations described in \eqref{eq:ass1Phi}-\eqref{pert_decay}, the degenerate ground state of the unperturbed model may split into three low-lying energies, which for $s$ sufficiently small are separated from the higher spectrum of $H_L(s)$. Denoting the eigenvalues of $H_L(s)$ in ascending order by $E_{0,L}(s)\leq E_{1,L}(s)\leq E_{2,L}(s)\leq \ldots,$ we are interested in the gap above this potential splitting:
\begin{equation}
    \gap(H_L(s)) = E_{3,L}(s)-E_{2,L}(s)\,.
\end{equation}
It follows from $\gap(H_L(0))=2$ and the continuity of the energies, that this gap is continuous and strictly positive for sufficiently small $s$. Hence, for any $\gamma\in (0,2)$, we may define $s_\gamma^L>0$ to be the supremum of all $s\in [0,1]$ such that 
\begin{equation}\label{s-gamma-L}
    \gap(H_L(s)) \geq \gamma \qquad \mbox{for all}\;0\leq s < s_\gamma^L.
\end{equation}
\begin{equation}
 s_\gamma^L=\min\{1,\inf \{s\in[0,\infty):E_{3,L}(s)-E_{2,L}(s)<\gamma\}\}>0\,.
\end{equation}
That $s_\gamma^L$ is well defined is trivial by continuity of eigenvalues. Our goal will be to provide a nontrivial lower bound on $s_\gamma^L$ that can be made uniform in the system size. This will be achieved in Theorem~\ref{thm:stability} which will be a consequence of the form bound result, Proposition~\ref{prop:formbound}. As will be discussed in Section~\ref{sec:thermodynamiclimit}, a secondary consequence of Proposition~\ref{prop:formbound} will be that any lifting of the three-fold degeneracy at the bottom of the spectrum in finite volume vanishes in the thermodynamic limit, see Theorem~\ref{thm:thermodynamiclimit}.

\begin{proposition}[Form Bound]\label{prop:formbound}
Suppose that $H_L(s)$ is as in~\eqref{generalHamiltonian} for a perturbation satisfying Assumption~\ref{assumptionPhi} and fix $\gamma\in(0,2)$. Then, for all $0\leq s\leq s_\gamma^L $, there exist a unitary $U_L(s)$, constants $\overline{E}_L(s)$, $\beta_L$ and $\delta_L$, and self-adjoint operators $V_L(s)$ and $\Delta_L(s)$, such that
\begin{equation}\label{Ham_Decomp}
U_L(s)^* H_L(s) U_L(s) = H_L(0) + V_L(s) + \Delta_L(s) 
+ \overline{E}_L(s) \mathbb{1}
\end{equation}
with
\begin{eqnarray}\label{formbound}
|\langle \psi, V_L(s) \psi\rangle|&\leq& s\beta_L \langle\psi,H_L(0)\psi\rangle, \quad \psi\in\mathcal{H}_L \label{beta_L}\\
\Vert \Delta_L(s)\Vert &\leq& s\delta_L. \label{delta_L}
\end{eqnarray}
\end{proposition}

We discuss the explicit form of the quantities appearing in Proposition~\ref{prop:formbound} and their key features before turning to the general stability result. 

For all $s\in [0,s_\gamma^L]$, the unitary $U_L(s)$ is the one that implements the spectral flow automorphism (also called the quasi-adiabatic evolution) associated with $\gamma$ \cite[Sec. 6]{nachtergaele:2019}. This automorphism satisfies a Lieb-Robinson bound and, denoting by $P_L(s)$ the orthogonal projection onto the spectral subspace of $H_L(s)$ associated with $\{E_{i,L}(s):i=0,1,2\}$, it relates $P_L(s)$ with $P_L:=P_L(0)$ via
\begin{equation}\label{spectral_flow_property} 
U_L(s)^*P_L(s)U_L(s) = P_L.
\end{equation}
As a consequence, the ground state space of $H_L(0)$ is the spectral subspace of $U_L(s)^*H_L(s)U_L(s)$ associated with $\{E_{i,L}(s):i=0,1,2\}$, and this makes the unitarily equivalent Hamiltonian more amenable to proving a form bound as opposed to the original perturbed model, $H_L(s)$.

Denoting by $\omega=\frac{1}{3}(\omega_0+\omega_1+\omega_2)$ the average of the three ground states of $H_L(0)$, the constant $\overline{E}_L(s)$ is the expectation of the unitarily transformed Hamiltonian in this state:
\begin{equation}\label{avg_energy}
    \overline E_L(s)=\omega\left(U_L(s)^*H_L(s)U_L(s)\right).
\end{equation}
By linearity, this is equal to $\overline E_L(s)=\omega(\tilde{V}_L(s))$, where $\tilde{V}_L(s)$ is the effective perturbation 
\[\tilde{V}_L(s) = U_L(s)^*H_L(s)U_L(s)-H_L(0),\] 
and we prove that Proposition~\ref{prop:formbound} is satisfied with $V_L(s)$ and $\Delta_L(s)$ given by
\begin{equation}\label{V_and_Delta}
 V_L(s)=(\mathbb1-P_L)(\tilde V_L(s)-\overline E_L(s))(\mathbb1-P_L),\qquad
 \Delta_L(s)=P_L(\tilde V_L(s)-\overline E_L(s))P_L,
\end{equation}
which, up to an energy shift, are the block-diagonal components of the effective perturbation with respect to the excited states, resp. ground states, of $H_L(0).$  We note that with these definitions, \eqref{Ham_Decomp} is an immediate consequence of \eqref{spectral_flow_property}.  

 
The explicit expressions we prove for $\delta_L$ and $\beta_L$ will be associated to decomposing $\tilde{V}_L(s)$ into an interaction $\tilde{\Phi}_x(n,s)$ as in~\eqref{transformed_pertubration} whose norm decays as in ~\eqref{transformed_decay} for a stretched exponential function~$ g_{\tilde\Phi}(n) $.  Denoting by
\begin{equation}\label{def:g1} g_{\tilde\Phi}^{(1)}(k):=\sum_{n\geq k } g_{\tilde\Phi}(n), 
\end{equation}
the tail sum of $g_{\tilde{\Phi}}$, the constants in Proposition~\ref{prop:formbound} may then be taken as
\begin{equation}\label{form_bound_constants}
\begin{aligned}
 \delta_L&:=2L g_{\tilde\Phi}(\ell_L),\quad
 \beta_L&:=\epsilon_L+2\sum_{n=3}^{\ell_L}(2n-1)\left(g_{\tilde{\Phi}}(n-1)+2g_{\tilde{\Phi}}^{(1)}(n-2)\right) 
\end{aligned}
\end{equation}
where $\epsilon_L = 4\ell_L^2g_{\tilde{\Phi}}(\ell_L)+2\ell_Lg_{\tilde{\Phi}}(\ell_L-1)$. The value of $\epsilon_L$ can be slightly improved, but the important property is that both $\delta_L$ and $\epsilon_L$ tend to zero with stretched exponential decay.

\begin{theorem}[Stability]\label{thm:stability}
Assume that $H_L(s)$ is as in Proposition \ref{prop:formbound}.
Then, for all $\gamma\in (0,2)$,
\begin{equation} \label{stabglegap}
\gap H_L(s) \geq \gamma, \mbox{ for all } s\in [0,s_\gamma^{L}]
\end{equation}
where 
\begin{equation}\label{s_gamma_bound}
    s^{L}_\gamma \geq \min\{ 1, \frac{2-\gamma}{2\beta_{L} +\delta_{L}}\}.
\end{equation}
\end{theorem}

We give the proof of Theorem~\ref{thm:stability} under the assumption that Proposition~\ref{prop:formbound} holds for the operators $U_L(s)$, $V_L(s)$ and $\Delta_L(s)$ discussed in \eqref{spectral_flow_property}-\eqref{V_and_Delta}.

\begin{proof}
    The spectral flow property \eqref{spectral_flow_property} implies that $\ker H_L(0)$ is the spectral subspace of $U_L(s)^*H_L(s)U_L(s)$ associated to $E_{i,L}(s)$, $i=0,1,2$. Thus, fixing any $\psi\in \ker H_L(0)$, applying \eqref{Ham_Decomp}, \eqref{delta_L}, and \eqref{V_and_Delta} gives
    \[(\overline{E}_L(s)-s\delta_L)\|\psi\|^2
    \leq \langle \psi, U_L(s)^*H_L(s)U_L(s)\psi\rangle \leq (\overline{E}_L(s)+s\delta_L) \|\psi\|^2\,.
    \]
    Then, for $i=0,1,2$:
    \begin{equation}\label{eq:uppbEV}
        |E_{i,L}(s)-\overline{E}_L(s)| \leq s\delta_L .
    \end{equation}

    Conversely, for any vector $\psi\in \mathrm{ran}(\mathbb{1}-P_L)$ and $s$ for which $s\beta_L<1$, \eqref{Ham_Decomp}, \eqref{beta_L} and \eqref{V_and_Delta} imply 
    \[
    (\overline{E}_L(s) + 2-2s\beta_L)\|\psi\|^2 \leq \braket{\psi}{U_L(s)^*H_L(s)U_L(s) \psi}\,.
    \]
    Here, we use that $2\|\psi\|^2\leq \braket{\psi}{H_L(0)\psi}$ since $\gap(H_L(0))=2.$ Thus, 
    \[E_{3,L}(s) \geq \overline{E}_L(s) + 2-2s\beta_L.\] 
    Given the upper bound on $E_{2,L}(s)$ from~\eqref{eq:uppbEV}, one concludes
    \[
    \gap(H_L(s))=E_{3,L}(s)-E_{2,L}(s)\geq 2-2s\beta_L-s\delta_L\,,
    \]
       from which it follows that $\gap(H_L(s))\geq \gamma$ if $s\leq \frac{2-\gamma}{2\beta_L+\delta_L}\ $.
\end{proof}

The assumptions for Proposition~\ref{prop:formbound} are sufficient for proving the stability result in Theorem~\ref{thm:stability}. Our main application of interest -- the Haldane pseudo-potential -- $H_L(s)$ also conserves the dipole moment for all $s$. It follows that if the perturbation is not only translation invariant but also preserves the dipole symmetry, the ground state of the perturbed model has exact three-fold degeneracy in finite volume with periodic boundary conditions. In other words, there is no splitting of the three lowest perturbed eigenvalues even in finite volume. If one adds this requirement to Proposition~\ref{prop:formbound}, the lower bound on $s_\gamma^L$ can be improved to the following.

\begin{corollary}\label{cor:dipole} Suppose that $H_L(s)$ is as in in~\eqref{generalHamiltonian} for a perturbation satisfying Assumption~\ref{assumptionPhi} and that $H_L(s)$ commutes with the dipole unitary from \eqref{dipole_unitary}, $[H_L(s),D_L]=0$ for all $s\geq 0$. Then, 
\begin{equation}\label{dipole_stability_bound}
    s_\gamma^L \geq \min\{1, \frac{2-\gamma}{2\beta_L}\} \qquad\forall\, \gamma\in(0,2)
\end{equation}
where $\beta_L$ is as in \eqref{form_bound_constants}. Moreover, the ground state space of $H_L(s)$ is three-dimensional for all $0 \leq s \leq s_\gamma^L.$
\end{corollary}

\begin{proof} This is an immediate consequence of showing that, under the additional assumption, 
\[\Delta_L(s)=0 \qquad \forall\; 0\leq s\leq s_\gamma^L.\]

Let $T_L\in \mathcal{A}_{\Lambda_L}$ be the unitary implementing the translation operator, i.e. $\tau(A) = T_LAT_L^*$ for all  $A\in \mathcal{A}_{\Lambda_L}$, and $Q_L= \exp\left(\frac{2\pi i}{L}\mathcal{N}\right)$ the unitary implementing gauge transformations. With the dipole unitary \eqref{dipole_unitary}, these satisfy the following relations:
\begin{equation}\label{dipole_relations}
    D_LT_L = Q_LT_L D_L,\qquad Q_LT_L=T_LQ_L,\qquad Q_LD_L=D_LQ_L\,.
\end{equation}

Since $H_L(s)$ commutes with $Q_L$ and $D_L$, there is a ground state  $\varphi\in \mathcal{H}_{L, M_L}$ that is an eigenvector of $D_L$:
\[
H_L(s) \varphi = E_{0,L}(s) \varphi, \qquad D_L\varphi = e^{i\theta}\varphi,\quad \text{with}\quad \theta\in[0,2\pi).
\]
Recalling that $M_L=L/3$, the operator relations \eqref{dipole_relations} imply
\[
D_LT_L^j\varphi = T_L^jQ_L^jD_L\varphi = e^{i(\theta+2\pi j/3)}T_L^j\varphi\,.
\]
Thus, $\{\varphi,\,T\varphi,\,T^2\varphi\}$ are eigenvectors of $D_L$ with distinct eigenvalues, and hence are an orthogonal set. By translation invariance, these are all eigenvectors of $H_L(s)$ with energy $E_{0,L}(s)$. For any $0\leq s \leq s_\gamma^L,$ this implies the ground state space of $H_L(s)$ is three dimensional, $P_L(s)$ is the orthogonal projection onto this subspace, and $\overline{E}_L(s) = E_{0,L}(s)$. Considering the definition of $\Delta_L(s)$ from \eqref{V_and_Delta}, the combination of these observations with the spectral flow property \eqref{spectral_flow_property} yields $\Delta_L(s)=0.$ Therefore, Proposition~\ref{prop:formbound} and Theorem~\ref{thm:stability} hold with $\delta_L=0$.
\end{proof}

\subsection{The Local Topological Quantum Order condition and the thermodynamic limit}\label{sec:thermodynamiclimit}\label{sec:LTQO}
We use the Bravyi-Hastings-Michalakis approach for spectral gap stability to prove Proposition~\ref{prop:formbound} in Section \ref{sec:formbound}. This approach was first developed in \cite{BHM,MZ} for Hamiltonians with a unique infinite-volume frustration-free ground state, and extended to models with discrete symmetry breakings in \cite[Sec.~8]{nachtergaele:2022}. In all these works, one shows that a form bound of the type in \eqref{formbound} holds for any perturbation with sufficient decay properties so long as the ground states of the unperturbed model satisfy a Local Topological Quantum Order (LTQO) condition. Roughly speaking, LTQO captures that the finite volume ground states are approximately indistinguishable by a class of local observables that includes the perturbation terms. We will see that the necessary LTQO conditions for the unperturbed model in question, $K_{\infty,L}$, are trivially satisfied.

The Hamiltonian $K_{\infty,L}$ has a $\mathbb{Z}_3$-symmetry-breaking which leads to three distinct pure infinite volume ground states, $\omega_0, \omega_1$, and $\omega_2$, which are product occupation states related by translation by 1 and 2 lattice spacings. The LTQO property to prove Theorem~\ref{thm:stability} is for observables that cannot detect these translations. Namely, this is the linear space $\mathcal{A}_{[x-n,x+n]}^{\mathbb{Z}_3}\subseteq \mathcal{A}_{[x-n,x+n]}^+$ consisting of all observables $A$ of the form
\begin{equation}\label{translationinvariant}
A=\tau^{-1}(B)+B+\tau(B), 
\mbox{ with } B\in\mathcal{A}_{[x-n+1,x+n-1]}^+
\end{equation}
where $\tau$ is the translation by one lattice spacing. This does not affect the class of perturbations $\Phi_x(n)$ to which our results apply since any translation invariant interaction can be rewritten in terms of observables of the form \eqref{translationinvariant} by averaging.

In Section~\ref{sec:formboundproof}, we prove Proposition~\ref{prop:formbound} using that the ground states of $K_{\infty,L}$ satisfy the following \emph{$\mathbb{Z}_3$-symmetric LTQO condition}. To state this precisely, for any $x\in \Lambda_L$, let
\[H_{[x-n,x+n]}=\sum_{y=x-n+1}^{x+n-1}h_y\] 
denote the unperturbed Hamiltonian on $[x-n,x+n]$ with open boundary conditions for $ n<\ell_L$ and $H_L(0)$ otherwise. Further, denote by $P_{[x-n,x+n]}$ its ground state projection, which is again three-dimensional and spanned by the Tao-Thouless product states associated with the configurations $100100\ldots,\,010010\ldots,\, 001001\ldots\in\{0,1\}^{2n+1}$. The $\mathbb{Z}_3$-symmetric LTQO condition says that these ground states cannot be distinguished by non-global elements of this linear space. Specifically, for any $n \leq \ell_L-1$ and $A\in\mathcal{A}_{[x-n,x+n]}^{\mathbb{Z}_3}$,
\begin{equation}\label{LTQO}
\Vert P_{[x-n-k, x+n+k]} A P_{[x-n-k, x+n+k]}  - \omega(A) P_{[x-n-k, x+n+k]} \Vert 
\leq 2\Vert A\Vert \Ind_{<1}(k). 
\end{equation}
where we recall that $\omega=\frac{1}{3}(\omega_0+\omega_1+\omega_2)$. This bound will be easily derived from the stronger $\mathbb{Z}_3$-broken LTQO condition, which we now introduce.

One is also often interested in spectral gaps of the infinite system as well as their stability under perturbations. As is shown in \cite[Thm. 8.3]{nachtergaele:2022}, proving gap stability for the three infinite-volume ground states associated with $K_{\infty,L}$ under the same class of perturbations follows if the \emph{$\mathbb{Z}_3$-broken LTQO condition} holds, see specifically \cite[Ass. 8.2]{nachtergaele:2022}. 

To state this condition for the unperturbed model at hand, recall that $\omega_i=\braket{\psi_i}{(\cdot)\psi_i}$ denotes the state generated by the $i$-th Tao-Thouless state $\psi_i\in \mathcal{H}_L$, and let $P^i_{[x-n,x+n]}$, $i=0,1,2$, denote the corresponding rank-1 projection whose range is the product state on $2n+1$ sites whose occupation agrees with $\psi_i$ on $[x-n,x+n].$ Using the specific occupation patterns of the Tao-Thouless states, it is easy to show that the following $\mathbb{Z}_3$-broken LTQO condition holds for any $A\in\mathcal{A}_{[x-n,x+n]}^+ $ with $ n \leq \ell_L-2$, and $i,j\in\{0,1,2\}$
\begin{equation}\label{LTQOsb}
\Vert P^i_{[x-n-k, x+n+k]} A P^j_{[x-n-k, x+n+k]}  - \delta_{ij} \omega_i(A) P^i_{[x-n-k, x+n+k]} \Vert \leq 2 \Vert A \Vert \Ind_{<2}(k)
\end{equation}
Considering \eqref{translationinvariant} and using $P_{[x-n,x+n]}=\sum_i P^i_{[x-n,x+n]}$ and $\omega(A)=\omega_i(A)$ for any $A\in \mathcal{A}^{\mathbb{Z}_3}_{[x-n,x+n]}$ and $i=0,1,2$, it is easy to show that the $\mathbb{Z}_3$-broken LTQO condition implies the $\mathbb{Z}_3$-symmetric LTQO condition when $k\geq 1$. The bound for $k=0$ is simply the trivial bound. 

Due to constraints imposed by finite volumes and boundary conditions, interactions that include terms of arbitrarily long range will effectively be volume dependent. To state the stability result in the thermodynamic limit one needs to assume a suitable notion of convergence of the interaction. One such notion is convergence of interactions $\Phi^L \to\Phi$ {\em locally in F-norm}, see \cite[Def. 3.7]{nachtergaele:2019}. For our purposes, it suffices to assume that the interactions $\Phi^L$ are of stretched exponential decay as in \eqref{pert_decay} for $L$-independent constants, $C, a, \theta >0$ such that
\begin{equation}\label{locally_in_Fnorm}
\lim_{L\to\infty} \sum_{n\geq 2} e^{an^\theta} \Vert \Phi_x(n) - \Phi^L_x(n)\Vert =0, 
\end{equation}
for all $x$ (by translation invariance, equivalently, for one $x$). This is clearly satisfied for the Haldane pseudopotential with periodic boundary conditions. Then, the limiting interaction $\Phi_x(n)$ defines the generator of the dynamics $e^{it\delta}$ of the perturbed infinite-volume pseudopotential model with $\delta$ given by:
$$
\delta(A)= \sum_{x\in\mathbb{Z}} [h_x,A] + s\sum_{x\in\mathbb{Z}} \sum_{n\geq 2}[\Phi_x(n), A], \mbox{ for } A\in\mathcal{A}_X, |X| <\infty.
$$

\begin{theorem}[Thermodynamic limit]\label{thm:thermodynamiclimit}
In the setting of Proposition~\ref{prop:formbound}, assume \eqref{locally_in_Fnorm}. Then, for each $\gamma\in(0,2)$ there exists $s_\gamma>0$ such that,
for $0\leq s\leq s_\gamma$, the finite-volume spectral flows converge in norm on every local observable to a translation-covariant quasi-local
automorphism $\alpha_s$ on the CAR algebra on $\mathbb{Z}$. The states
\[
 \omega_i^s=\omega_i\circ\alpha_s,\qquad i=0,1,2,
\]
are distinct pure ground states related by translation. Their GNS
Hamiltonians have a simple ground state eigenvalue at zero and spectrum
contained in $\{0\}\cup[\gamma,\infty)$.
\end{theorem}

We will show in Section \ref{sec:formbound} that the constants $\beta_L$ and $\delta_L$ in Proposition \ref{prop:formbound} 
satisfy 
\[\sup_{L\geq L_0} \beta_L =:\beta <\infty,\quad \text{and}\quad \lim_{L\to\infty} \delta_L = 0.\] 
Therefore, Theorem \ref{thm:stability} provides a uniform lower bound for $\gap H_L(s)$ with $L\geq L_0$ and appropriately chosen $s$. Specifically, \eqref{s_gamma_bound} can be further bounded to show that for any $\gamma\in (0,2)$, there is $s_\gamma$ such that $\gap H_L(s)\geq \gamma$ for all $s\in [0,s_\gamma]$ and $L\geq L_0$. By standard arguments (see for example \cite[Prop. 5.4]{bachmann:2016} and \cite[Thm.~8.3 and Sec.~8.4.2]{nachtergaele:2022}) this uniform lower bound carries over to the GNS Hamiltonian of any weak$^*$-limit of the finite volume ground states. 

Since the quasi-adiabatic evolution $A\mapsto U_L(s)^* A U_L(s)$ satisfies a Lieb-Robinson bound, its limit as $L\to\infty$ converges to a strongly continuous cocycle of automorphisms $\alpha_s$ on the algebra of quasi-local observables of the infinite chain \cite{nachtergaele:2019}. The three pure ground states obtained in this way are then given by
\begin{equation}\label{eq:pure}
    \omega_i^s(A) =\omega_i (\alpha_s(A)), \quad i=0,1,2.
\end{equation}

The Hamiltonians $H_L(s)$ have unit eigenvectors $\phi_{i,L}^s$, $i=0,1,2$, belonging to their three lowest eigenvalues $E_{0,L}(s)\leq E_{1,L}(s)\leq E_{2,L}(s)$. Since the unperturbed Hamiltonian as well as the perturbations are translation-invariant, these can be chosen as simultaneous eigenvectors of $H_L(s)$ and the translation operator. Using \eqref{LTQOsb} it is then straightforward to show that
$$
\lim_{L\to\infty} \langle \phi_{i,L}^s, A\phi_{i,L}^s\rangle=\omega(\alpha_s(A)) = \frac{1}{3}(\omega_0^s(A) + \omega_1^s(A) + \omega_2^s(A)), \quad i=0,1,2.
$$
Clearly, any thermodynamic limit of a state defined by the simultaneous eigenvectors of the translation operator must be a translation invariant state. Within the convex hull of these three states, the only translation-invariant state is their equal mixture, as obtained in the limit above.

\subsection{Proving the form bound}\label{sec:formbound}

It remains to prove Proposition~\ref{prop:formbound}. As such, we fix a choice $\gamma\in(0,2)$, and let $U_L(s)$ denote the corresponding unitary implementing the spectral flow automorphism for any $0\leq s \leq s_\gamma^L$ and $L\in 3\mathbb{N}$. This choice of $\gamma$ will remain fixed throughout this section.

We note that the spectral flow property \eqref{spectral_flow_property} implies that
\[
[\tilde{V}_L(s), P_L] = 0
\]
where $\tilde{V}_L(s)=U_L(s)^*H_L(s)U_L(s)-H_L(0)$ and $P_L$ is the orthogonal projection onto $\ker H_L(0)$. Thus, it trivially follows that \eqref{Ham_Decomp} holds with $V_L(s)$ and $\Delta_L(s)$ as defined in \eqref{V_and_Delta}. 

In order to utilize the LTQO property to prove the desired form bound in \eqref{beta_L}-\eqref{delta_L}, we will make use of the fact that $\tilde{V}_L(s)$ can be decomposed into a sum of local terms satisfying additional properties. Namely, this can be recognized as the Hamiltonian associated with a local interaction 
\begin{equation}\label{transformed_pertubration}
\tilde{V}_L(s) = \sum_{x\in \Lambda_L}\sum_{n=2}^{\ell_L}\tilde{\Phi}_x(n,s), \qquad \mbox{with}\; \tilde{\Phi}_x(n,s)\in  \mathcal{A}_{[x-n,x+n]}^{\mathbb{Z}_3}  \; \mbox{for} \; n < \ell_L, 
\end{equation}
such that the norm of each term is linear in $s$ and decays in the support radius, $n$; specifically, 
\begin{equation}\label{transformed_decay}
    \|\tilde{\Phi}_x(n,s)\| \leq s g_{\tilde{\Phi}}(n)
\end{equation}
with $g_{\tilde{\Phi}}$ again a function with at least stretched exponential decay that is independent of $L$, see \eqref{pert_decay}. Moreover, this decomposition can be chosen in such a way that the full sum over all terms anchored at a fixed site $x$, commutes with the global ground state projection, i.e.
\begin{equation}\label{achored_commutant}
    [\tilde{\Phi}_x(s),P_L] = 0 \quad\text{where}\quad \tilde{\Phi}_x(s) := \sum_{n=2}^{\ell_L}\tilde{\Phi}_x(n,s)\,.
\end{equation}

The process for obtaining this decomposition is somewhat involved and requires proving Lieb-Robinson bounds for a number of maps. All of these maps are related to Heisenberg dynamics, so the desired decay estimates are not so unexpected, but the details are cumbersome. This was worked out in detail in \cite[Sec.~4]{nachtergaele:2022} for quantum spin systems relying heavily on the quasi-local map theory developed in~\cite{nachtergaele:2019}. The appropriate modifications needed for these bounds to carry over exactly to the lattice fermion setting considered here were worked out in \cite{nachtergaele:2018}. We briefly outline how this is achieved, pointing to the relevant content in \cite{nachtergaele:2018,nachtergaele:2019,nachtergaele:2022} and then continue with the proof of the proposition. However, if one simply wants to accept the existence of this decomposition, they can continue immediately to Section~\ref{sec:formboundproof}.

\subsubsection{An initial decomposition} To ease notation in the remainder of Section~\ref{sec:formboundsection}, we will use 
\[\alpha_s(A) = U_L(s)^*AU_L(s)\] 
to denote the spectral flow automorphism. This slight abuse of notation should not cause confusion with the parameter $\alpha$ defining the pseudo-potential, as the latter will not appear. 

The key ingredient for producing the desired decomposition for \eqref{transformed_pertubration} comes from introducing a weighted integral operator $\mathcal{F}_s:\mathcal{A}^+_{\Lambda_L}\to\mathcal{A}^+_{\Lambda_L} $ for each $0\leq s \leq s_\gamma^L$ defined by
\begin{equation}
\mathcal{F}_s(A) = \int_{-\infty}^\infty w_\gamma(t)\tau_t^{H_L(s)}(A)dt
\end{equation}
where $\tau_t^{H_L(s)}$ is the Heisenberg dynamics generated by $H_L(s)$, and $w_\gamma\geq 0$ is a normalized $L^1(\mathbb{R})$ function that is bounded from above by a function with stretched exponential decay and whose Fourier transform satisfies $\hat{w}_\gamma(x) = 0$ for any $|x|\geq \gamma$. See \cite[Sec.~6]{nachtergaele:2019} for the explicit definition of $w_\gamma$ and more details regarding these properties. Recalling that $P_L(s)$ is the spectral projection from \eqref{spectral_flow_property}, it is an immediate consequence of the property of $\hat{w}_\gamma$ that for any $0\leq s \leq s_\gamma^L$
\begin{equation}\label{weighted_int_commutator}
[\mathcal{F}_s(A),P_L(s)] = 0 \qquad \mbox{for all}\, A\in \mathcal{A}_{\Lambda_L}^+\,
\end{equation}
as the subsets of $\spec(H_L(s))$ associated to $P_L(s)$ and $\mathbb{1}-P_L(s)$ are separated by at least $\gamma$.

Since $\mathcal{F}_s(H_L(s))=H_L(s)$ for all $s$, by linearity we may rewrite
\begin{align}
    \tilde{V}_L(s) & = \alpha_s\circ\mathcal{F}_s(H_L(s))-\mathcal{F}_0(H_L(0)) \nonumber \\
    & = \sum_{x\in \Lambda_L}\left(\alpha_s\circ\mathcal{F}_s(h_x)-\mathcal{F}_0(h_x) + s \sum_{n=2}^{\ell_L} \alpha_s\circ\mathcal{F}_s(\Phi_x(n))\right).
\end{align}
Hence, defining
\begin{equation}\label{global_x_terms}
    \widehat{\Phi}_x(s) := (\alpha_s\circ\mathcal{F}_s-\mathcal{F}_0)(h_x) + s\sum_{n=2}^{\ell_L} \alpha_s\circ\mathcal{F}_s(\Phi_x(n)),
\end{equation}
it follows from \eqref{spectral_flow_property} and \eqref{weighted_int_commutator} that $[\widehat{\Phi}_x(s), P_L]=0$ for all $x\in\Lambda_L$. We now decompose $\widehat{\Phi}_x(s)$ as a translation invariant interaction $\widehat{\Phi}_x(n,s)\in\mathcal{A}_{[x-n,x+n]}^+$, with $1\leq n\leq\ell_L$, for which a norm bound of the type in \eqref{transformed_decay} holds. By averaging this result, we obtain the desired interaction 
\[\tilde{\Phi}_x(n,s) = \frac{1}{3}\left(\tau^{-1}(\widehat{\Phi}_x(n-1,s))+\widehat{\Phi}_x(n-1,s)+\tau(\widehat{\Phi}_x(n-1,s))\right)\in \mathcal{A}_{[x-n,x+n]}^{\mathbb{Z}_3}, \quad 2\leq n<\ell_L, \]
and the final term collects both remaining radii
\[
\tilde{\Phi}_x(\ell_L,s)=\frac13\sum_{j=-1}^{1}\tau^j\!\left(\widehat{\Phi}_x(\ell_L-1,s)+\widehat{\Phi}_x(\ell_L,s)\right).
\]
This interaction satisfies \eqref{transformed_pertubration}-\eqref{achored_commutant} as claimed with $g_{\tilde{\Phi}}(n) = g_{\widehat{\Phi}}(n-1)+g_{\widehat{\Phi}}(n)$.

The decay bound \eqref{transformed_decay} is a consequence of the fact that $\alpha_s$ and $\mathcal{F}_s$ are locally bounded, quasi-local maps $ \mathcal{K} $, meaning there exist constants $C,B>0$ and $p,q\in \mathbb{N}_0$ and a decay function $G_{\mathcal{K}}:[0,\infty)\to[0,\infty)$ so that for all $A\in \mathcal{A}_X^+$, $X\subseteq \Lambda_L$
\begin{enumerate}
    \item (Local bound) $\|\mathcal{K}(A)\| \leq B|X|^p\|A\|$
    \item (Quasi-local) for any $B\in\mathcal{A}_Y$, $Y\subseteq \Lambda_L$ with $X\cap Y = \emptyset,$
    \[
    \|[\mathcal{K}(A),B]\| \leq C|X|^q \| A \|  \| B \| \ G_{\mathcal{K}}(d(X,Y)).
    \]
\end{enumerate}
For $\mathcal{K}\in \{ \alpha_s, \mathcal{F}_s\}$, the choices for $B,C,p,q$ and $G_{\mathcal{K}}$ can be made uniform in $L$ and $s\in[0,1]$. More specifically, for $\alpha_s$ there exists a coefficient $C$ uniform in $s\in[0,1]$ and $L$ such that the quasi-local coefficient for $\alpha_s$ can be taken as $C_{s}=sC$. Moreover, if $H_L(s)$ is defined by a perturbation $\Phi_x(n)$ with stretched exponential decay with power $0 < \theta < 1 $ as in \eqref{pert_decay}, the decay function for $\alpha_s$ and $\mathcal{F}_s$ can be taken to have stretched exponential decay for any $0<\theta'<\theta$, see \cite[Sec. 6]{nachtergaele:2019}. 
For each fixed such $\theta'$, the constants are uniform in $L$ and $s$;
however, no uniformity is asserted as $\theta'\to\theta$.

For any $X\subseteq \Lambda_L$ let 
\[X(n) = \{y\in\Lambda_L: d(X,y) \leq n\}.\] 
For $Y\subseteq\Lambda_L$, let
$\Pi_Y:\mathcal A_{\Lambda_L}^+\to\mathcal A_Y^+$ be the restriction of the normalized-trace-preserving
conditional expectation from
\cite{nachtergaele:2018} to the even part of the CAR algebra, $\mathcal A_{\Lambda_L}^+$. This map is contractive,
and is covariant under translations and on-site gauge rotations.
The dynamics and spectral flow preserve evenness because the interactions
are even. All quasi-locality estimates below are applied to even
observables using these CAR conditional expectations.
For $A\in\mathcal A_X^+$ and a parity-preserving quasi-local map
$\mathcal K$, the resulting localization estimate is
\[
\|\mathcal{K}(A)-\Pi_{X(n)}(\mathcal{K}(A))\| \leq 2C|X|^q\|A\|G_{\mathcal{K}}(n).
\]
Thus, $\mathcal{K}(A)$ can be written as a sum of local terms with decay governed by $G_\mathcal{K}$ as
\begin{equation}\label{partial_trace_decomposition}
    \mathcal{K}(A) = \Pi_X(\mathcal{K}(A)) + \sum_{n\geq 1}(\Pi_{X(n)}-\Pi_{X(n-1)})(\mathcal{K}(A))\,.
\end{equation}
This will be used to write $\tilde{\Phi}_x(s)$ as the desired local interaction. Even though individually $\alpha_s$ and $\mathcal{F}_s$ are locally bounded and quasi-local, one needs to consider compositions and differences of these maps. Moreover, one needs to be able to extract the linear factor of $s$ in the decay estimates. It is these considerations that make this step involved.

It is clear that the difference of two locally bounded and quasi-local maps is itself locally bounded and quasi-local, with a decay function given by the sum of the original two decay functions. Moreover, given two locally bounded, quasi-local maps with sufficiently fast decay functions (faster than any polynomial is sufficient), the composition again enjoys these properties. In the case that both functions decay at least as fast as a stretched exponential, the decay function for the composition is again stretched exponential with slightly slower decay. See \cite[Section 5]{nachtergaele:2019} for more details and specifically \cite[Lemma 5.10]{nachtergaele:2019} for an expression for the resulting decay functions.

Thus, since both $\alpha_s\circ\mathcal{F}_s$ and $\mathcal{F}_0$ are quasi-local maps with stretched exponential decay, one can use \eqref{partial_trace_decomposition} to decompose each term in \eqref{global_x_terms} as a sum of strictly local terms, each of which is supported on a set $[x-n,x+n]$ with $ n \leq \ell_L $, and whose norm decays like a stretched exponential in $n$. The term $\widehat{\Phi}_x(n,s)$ is then taken to be the sum over all such terms with the same support: 
\begin{equation}\label{Phi_n}
\widehat{\Phi}_x(n,s) = \Delta_{[x-n,x+n]}^{1}((\alpha_s\circ\mathcal{F}_s-\mathcal{F}_0)(h_x)) + s\sum_{m=2}^n \Delta_{[x-n,x+n]}^{m}(\alpha_s\circ\mathcal{F}_s(\Phi_x(m)))
\end{equation}
where $\Delta_{[x-n,x+n]}^{m} = \Pi_{[x-m,x+m]}$ if $n=m$ and $\Delta_{[x-n,x+n]}^{m}=\Pi_{[x-n,x+n]}-\Pi_{[x-n+1,x+n-1]}$ if $n>m$; see \cite[Thm.~5.13 and Cor.~5.14]{nachtergaele:2019} for more details. Since the CAR conditional expectation is covariant under translations:
\[
\tau\circ\Pi_{[x-n,x+n]}= \Pi_{[x+1-n,x+1+n]}\circ \tau
\]
it follows from the translation invariance of $\Phi$ that $\widehat{\Phi}$ is also translation invariant. 

We note that the second term in \eqref{Phi_n} has the desired linear prefactor $s$. To see that a prefactor $s$ can be extracted from the term involving $h_x$, we rewrite
\begin{equation}\label{s_linear}
(\alpha_s\circ\mathcal{F}_s-\mathcal{F}_0)(h_x) = (\alpha_s-\mathbb{1})\circ\mathcal{F}_s(h_x)+(\mathcal{F}_s-\mathcal{F}_0)(h_x)\,.
\end{equation}
Thinking of $s$ as a time parameter, the spectral flow can be recognized as the Heisenberg dynamics generated by a $s$-dependent interaction with a Lieb-Robinson bound, see \cite[Section 6]{nachtergaele:2019}. Since $\alpha_s(A)$ is Lipschitz continuous in $s$ for any fixed $A\in \mathcal{A}_{\Lambda_L}^+$, both the local bound and quasi-local coefficients for $\alpha_s-\mathbb{1}$ can be taken proportional to $s$ independent of $L$. Moreover, this prefactor $s$ persists after the composition with $\mathcal{F}_s$. See the proof of \cite[Lemma 4.4]{nachtergaele:2022} for the precise details of these claims. 

For the second term in \eqref{s_linear}, note that
\[
(\mathcal{F}_s-\mathcal{F}_0)(A) = \int_{-\infty}^\infty w_\gamma(t)(\tau_t^{H_L(s)}-\tau_t^{H_L(0)})(A)dt.
\]
As shown in \cite[Thm.~3.4]{nachtergaele:2019} and \cite[Ex.~5.6]{nachtergaele:2019}, the local bound and quasi-local constants for the difference $\tau_t^{H_L(s)}-\tau_t^{H_L(0)}$ are proportional to a norm defined with respect to the difference of the two associated interactions, i.e. $s\Phi_x(n)$, which is trivially proportional to $|s|$. This again propagates to the local bound and quasi-local coefficients, $B$ and $C$, for $\mathcal{F}_s-\mathcal{F}_0$. See \cite[Lemma 4.4]{nachtergaele:2022}\footnote{There is a term missing in equation (4.77) of \cite{nachtergaele:2022}. For a corrected derivation of the required estimate, see \cite{erratumNSYII}.} for more details.

After a careful analysis, \cite[Thm.~4.8]{nachtergaele:2022}, see also its fermionic analog \cite{nachtergaele:2018}, shows that the above observations can be used to prove that for any fixed choice $0<\theta'<\theta$
\begin{equation}\label{tildePhi}
\|\widehat{\Phi}_x(n,s)\|\leq sg_{\widehat{\Phi}}(n)    
\end{equation}
for a function $g_{\widehat{\Phi}}$ that is uniform in $x$, $L$, and $s\in[0,1]$ of stretched exponential decay with power $\theta'$.

\subsubsection{The proof of Proposition~\ref{prop:formbound}}\label{sec:formboundproof}
We fix $L\geq 12$ and $0<s\leq s_\gamma^L$, and recall that
\[\tilde V_L(s)=\alpha_s(H_L(s))-H_L(0)=V_L(s)+\Delta_L(s)+\overline{E}_L(s) \mathbb{1}\] 
satisfies \eqref{transformed_pertubration}-\eqref{achored_commutant}.
For any observable $A(s)$, we abbreviate
\[
A^\omega(s):=A(s)-\omega(A(s))\mathbb1, \] 
where $\omega=\frac13(\omega_0+\omega_1+\omega_2)$ is the average of the three product ground states of $H_L(0)$, and note that $\|A^\omega(s)\|\leq 2\|A(s)\|$. As a consequence, \eqref{V_and_Delta} can be expressed as
\[
V_L(s) = (\mathbb{1}-P_L)\tilde{V}_L^\omega(s)(\mathbb{1}-P_L), \qquad \Delta_L(s) =  P_L\tilde{V}_L^\omega(s)P_L
\]
where we use $\overline{E}_L(s) = \omega(\tilde{V}_L(s)).$

We first prove the norm bound on $\Delta_L(s)$ from \eqref{delta_L}. Let $x\in\Lambda_L$ be arbitrary. To simplify notation, for any $1\leq n \leq \ell_L$ we denote by $b_x(n)=[x-n,x+n]$ with indices modulo $L$, and $P_{b_x(n)}$ the orthogonal projection onto $\ker(H_{b_x(n)})$. Notice that $P_{b_x(\ell_L)}=P_L$.  Since $\tilde{\Phi}_x(n,s)\in \mathcal{A}_{[x-n,x+n]}^{\mathbb{Z}^3}$, the $\mathbb{Z}^3$-symmetric LTQO condition~\eqref{LTQO} gives
\[
\|P_L\tilde{\Phi}_x^\omega(n,s)P_L\|=\|P_{b_x(\ell_L)}\tilde{\Phi}_x(n,s)P_{b_x(\ell_L)}-\omega(\tilde{\Phi}_x(n,s))P_{b_x(\ell_L)}\| =0\quad \forall\, n <\ell_L\,.
\]
Thus, \eqref{transformed_decay}-\eqref{achored_commutant} imply
\begin{align}\label{eq:ltqo_application}
 \|P_L\tilde\Phi_x^\omega(s)P_L\|
 &\leq\sum_{n=2}^{\ell_L}
       \|P_L\tilde\Phi_x^\omega(n,s)P_L\|
 \leq2s g_{\tilde\Phi}(\ell_L)
\end{align}
and the desired bound follows from summing over $x$:
\begin{equation}\label{g_delta}
 \|\Delta_L(s)\|\leq 2sL g_{\tilde\Phi}(\ell_L)=s\delta_L.
\end{equation}

The form bound on $V_L(s)$ in \eqref{beta_L} is a consequence of recognizing $V_L(s)$ as a Hamiltonian associated to a local interaction, $\Phi_x(n,s)$, i.e.,
\begin{equation}\label{Final_perturbation}
V_L(s) = \sum_{x\in\Lambda_L}(\mathbb{1} - P_L)\tilde{\Phi}_x^{\omega}(s)(\mathbb{1} - P_L) = \sum_{x\in\Lambda_L}\sum_{n=4}^{\ell_L}\Phi_x(n,s)
\end{equation}
where the self-adjoint local terms satisfy
\begin{equation}\label{Phi_xn_properties}
 \Phi_x(n,s)\in\mathcal A_{b_x(n)}^+,\qquad
 \|\Phi_x(n,s)\|\leq s g_{L}^\Phi(n),\qquad
 \Phi_x(n,s)P_{b_x(n)}=0\,.
\end{equation}
For any $x\in\Lambda_L$, this will be defined as the sum of two parts 
\begin{equation}\label{final_interaction_sum}
   \Phi_x(n,s)=\theta_x^{(1)}(n,s)+\theta_x^{(2)}(n,s) 
\end{equation} 
each of which satisfies \eqref{Phi_xn_properties} and are obtained from decomposing $(\mathbb{1} - P_L)\tilde{\Phi}_x^{\omega}(s)(\mathbb{1} - P_L)$.

From \eqref{achored_commutant}, it is clear that
\begin{equation}\label{sum_on_n}
   (\mathbb{1} - P_L)\tilde{\Phi}_x^{\omega}(s)(\mathbb{1} - P_L)= \sum_{n=2}^{\ell_L}(\mathbb{1}-P_L) \tilde{\Phi}_x^\omega(n,s)(\mathbb{1}-P_L). 
\end{equation}
To produce the desired terms, for each $1\leq n \leq \ell_L-2$ we introduce a telescopic series defined in terms of ground state projections associated to an increasing sequence of finite volumes. Specifically, for $n\leq m \leq \ell_L-2$:
\begin{equation}\label{telescopic_series}
    \mathbb{1}-P_{b_x(m+2)}=\sum_{k=n}^mE_{k}^{(x,n )}
\quad
\text{where}
\quad
E_k^{(x,n)} = \begin{cases}
	\mathbb{1} - P_{b_x(n+2)}& k=n\\
	P_{b_x(k+1)} - P_{b_x(k+2)}& n< k \leq \ell_L-2
\end{cases}\,.
\end{equation}
Separating the $n=\ell_L$ and $ n = \ell_L-1 $ terms in \eqref{sum_on_n} and inserting this telescopic series in the remaining sum, one finds
\begin{align}\label{decomposition}
(\mathbb{1} - P_L)\tilde{\Phi}_x^{\omega}(s)(\mathbb{1} - P_L)=  (\mathbb{1} - P_L)\left( \tilde{\Phi}^\omega_x(\ell_L-1,s)+ \tilde{\Phi}^\omega_x(\ell_L,s)\right)(\mathbb{1} - P_L) & \notag \\
+ \sum_{n=2}^{\ell_L-2}\sum_{k,l=n}^{\ell_L-2}E_{k}^{(x,n)}\tilde{\Phi}_x^\omega(n,s)E_{l}^{(x,n)}&\,.
\end{align}
Extracting the $k=l=n$ term, for $2\leq n \leq \ell_L-3$ we define
\begin{equation*}
    \theta_x^{(1)}(n+2,s) := (\mathbb{1}-P_{b_x(n+2)})\tilde{\Phi}_x^\omega(n,s)(\mathbb{1}-P_{b_x(n+2)})\,.
\end{equation*}
The $n=\ell_L$ term includes the remaining term and those separated from the sum in \eqref{decomposition}, i.e.,
\begin{equation*}
    \theta_x^{(1)}(\ell_L,s) = (\mathbb{1}-P_{L})\left(\tilde{\Phi}_x^\omega(\ell_L-2,s) + \tilde{\Phi}_x^\omega(\ell_L-1,s)+\tilde{\Phi}_x^\omega(\ell_L,s)\right)(\mathbb{1}-P_L)\,.
\end{equation*}
These are clearly self-adjoint and satisfy the projection multiplication property from \eqref{Phi_xn_properties}. Moreover, using the norm bound \eqref{transformed_decay}
\begin{equation}\label{theta_1_norm}
\|\theta_x^{(1)}(n,s) \| \leq sg_{L,1}(n):= \begin{cases}
    2sg_{\tilde{\Phi}}(n-2) & 4\leq n \leq \ell_L-1 \\
    2s\left(g_{\tilde{\Phi}}(\ell_L-2) +g_{\tilde{\Phi}}(\ell_L-1)+g_{\tilde{\Phi}}(\ell_L)\right) & n = \ell_L
\end{cases}
\end{equation}

For $k>n$, the projection $E_k^{(x,n)}$ is independent of $n$, and we hence denote this by $E_k^{(x)}$. The second contribution $\theta_x^{(2)}(n,s)$ is defined by grouping the remaining terms in \eqref{decomposition} according to their support, i.e. $\max\{k,l\}+2$. Since the $k=l=n$ term in \eqref{decomposition} was used to define $\theta^{(1)}_x(n+2,s)$, this gives
\[
 (\mathbb{1} - P_L)\tilde{\Phi}_x^{\omega}(s)(\mathbb{1} - P_L) - \sum_{n=4}^{\ell_L}\theta_x^{(1)}(n,s) = \sum_{k=3}^{\ell_L-2}\theta_x^{(2)}(k+2,s)
\]
where, utilizing the telescopic property \eqref{telescopic_series}, 
\begin{align}
\theta_x^{(2)}(k+2,s) & = E_k^{(x)}A_{k-1}(\mathbb{1}-P_{b_x(k+2)})+(\mathbb{1}-P_{b_x(k+1)})A_{k-1}E_k^{(x)}\notag \\ 
\text{with}\quad A_{k-1} &: = \sum_{n=2}^{k-1}\tilde{\Phi}_x^\omega(n,s)\in \mathcal{A}_{b_x(k-1)}^+\,.
\end{align}
We point out that $\theta_x^{(2)}(k+2,s)$ is self-adjoint since $\mathbb{1}-P_{b_x(k+2)}= \mathbb{1}-P_{b_x(k+1)}+ E_k^{(x)}$ and satisfies the projection multiplication property from \eqref{Phi_xn_properties} by frustration-freeness. For completeness, we set $\theta^{(2)}_x(n,s)=0$ for $n=4.$

To estimate the norm of the $\theta_x^{(2)}$ terms, we use that for any $A\in \mathcal{A}_{b_x(m)}^+$ with $1\leq m\leq\ell_L-2$,
\begin{equation}\label{CLTQO}
    \|AP_{b_x(m')}\| = \|AP_L\|, \qquad \forall\, m'\geq m+2
\end{equation}
which is a consequence of the broken LTQO property \eqref{LTQOsb}. Recalling that for  $i=0,1,2$, $P_{b_x(m')}^i$ is the orthogonal projection onto the product ground state $\psi_i$ restricted to $b_{x}(m')$, \eqref{LTQOsb} gives
\[
P_{b_x(m+2)}^iA^*AP_{b_x(m+2)}^j = \delta_{i,j}\omega_i(A^*A)P_{b_x(m+2)}^i \implies \|AP_{b_x(m')}\|^2
 =\max_{i=0,1,2}\omega_i(A^*A)\,.
\]
 Since the $\omega_i$ are independent of $m'$, \eqref{CLTQO} immediately holds as this also holds when $m'=\ell_L$.

Given this, we conclude
\[
\|\theta_x^{(2)}(k+2,s)\| \leq 2\|A_{k-1}E_k^{(x)}\| \leq 2\|A_{k-1}P_{b_x(k+1)}\| \leq  2\|A_{k-1}P_L\|
\]
where for the second inequality we use the frustration-free property to write $E_k^{(x)}=P_{b_x(k+1)}E_k^{(x)}$. The definition of $A_{k-1}$ and the commutation relation \eqref{achored_commutant} then allow us to rewrite
\[
 A_{k-1}P_L
 =P_L\tilde\Phi_x^\omega(s)P_L
  -\sum_{n=k}^{\ell_L}\tilde\Phi_x^\omega(n,s)P_L.
\]
Taking norm bounds and using \eqref{eq:ltqo_application} hence yields
\begin{align}\label{decay_theta2}
 \|\theta_x^{(2)}(k+2,s)\|
 &\leq2\|P_L\tilde\Phi_x^\omega(s)P_L\|
       +2\sum_{n=k}^{\ell_L}\|\tilde\Phi_x^\omega(n,s)\| \notag \\
       & \leq sg_{L,2}(k+2):=4s g_{\tilde\Phi}(\ell_L)
       +4s g_{\tilde\Phi}^{(1)}(k).
\end{align}
where we recall that $g_{\tilde\Phi}^{(1)}(k)$ is the tail sum of $g_{\tilde\Phi}$, see \eqref{def:g1}. Hence, \eqref{Final_perturbation}-\eqref{Phi_xn_properties} hold with $\Phi_x(n,s)$ as in \eqref{final_interaction_sum} with the decay function 
\[g_{L}^{\Phi}(n) = g_{L,1}(n)+g_{L,2}(n),\]
where, for consistency, we set $ g_{L,2}(4) = 0$.

Now that the desired decomposition of $V_L(s)$ has been established, we can prove the form bound \eqref{beta_L}. This will be achieved by comparing $\Phi_x(n,s)$ to $H_{b_x(n)}$ for each $n$. Since $H_{b_x(n)}$ has open boundary conditions on $b_x(n)=[x-n,x+n]$ when $n<\ell_L$ while $H_{b_x(\ell_L)}=H_L(0)$, and these have slightly different properties, we collect the globally supported terms into a remainder term
\[R_L(s):=\sum_{x\in\Lambda_L}\Phi_x(\ell_L,s)\] 
which we treat separately. Fix any $\psi\in \mathcal{H}_L$. By the projection multiplication property in \eqref{Phi_xn_properties},
\begin{equation}\label{remainder_bound}
 |\braket{\psi}{R_L(s) \psi}| \leq \sum_{x\in \Lambda_L}\|\Phi_x(\ell_L,s)\|\|(\mathbb{1}-P_L)\psi\|^2 \leq \frac{sL}{2}g_L^{\Phi}(\ell_L)\braket{\psi}{H_L(0)\psi}   
\end{equation}
where we use that $\gap(H_L(0))=2$ implies $2(\mathbb{1}-P_L)\leq H_L(0)$.

The argument for the terms with $n<\ell_L$ follows by a similar argument. However, one has $\gap(H_{b_x(n)})=1$ for the open boundary conditions case. Since each unperturbed interaction term $h_y$ occurs in at most $2n-1$ of the interval Hamiltonians $H_{b_x(n)}$, we find
\begin{align}
 |\langle\psi,(V_L(s)- R_L(s))\psi\rangle|
 &\leq\sum_{x\in\Lambda_L}\sum_{n=4}^{\ell_L-1}
       \|\Phi_x(n,s)\|\,\|(\mathbb1-P_{b_x(n)})\psi\|^2 \notag \\
 &\leq s\sum_{n=4}^{\ell_L-1}g_{L}^\Phi(n)
       \sum_{x\in\Lambda_L}\langle\psi,H_{b_x(n)}\psi\rangle \notag \\
 &\leq s\sum_{n=4}^{\ell_L-1}(2n-1)g_{L}^\Phi(n)
                  \langle\psi,H_L(0)\psi\rangle. \label{bulk_bound}
\end{align}
The final value of $\beta_L$ in \eqref{form_bound_constants} is obtained from inserting the definition of $g_L^\Phi$ into \eqref{remainder_bound}-\eqref{bulk_bound}, collecting the $\ell_L$-dependent parts from \eqref{bulk_bound} and using $L/2\leq 2\ell_L-1$ to yield
\[
|\langle\psi,V_L(s)\psi\rangle| \leq s\beta_L\braket{\psi}{H_L(0)\psi}
\]
where, defining $\epsilon_L= 4\ell_L^2g_{\tilde{\Phi}}(\ell_L)+2\ell_Lg_{\tilde{\Phi}}(\ell_L-1)$,
\[
\beta_L= \epsilon_L+\sum_{n=3}^{\ell_L}(2n-1)\left(2g_{\tilde{\Phi}}(n-1)+4g_{\tilde{\Phi}}^{(1)}(n-2)\right)  \,.
\]
\qed

\subsection{Application to the Haldane pseudopotential Hamiltonian $H_{\alpha,L}$}\label{sec:pseudopotentalapplication} 
As explained in Section \ref{sec:comparison}, we prove a gap for $H_{\alpha,L}$ in the $1/3 $-filled sector and its stability by proving these properties for the comparison Hamiltonian $K_{\alpha,L}$ defined in \eqref{KalphaL}. We consider $K_{\alpha,L}$ as a perturbation of 
$K_{\infty,L}=\lim_{\alpha\to\infty} K_{\alpha,L}$ and set 
\[
H_L(s) = K_{\infty,L} + s ( K_{\alpha,L} - K_{\infty,L}) , \quad s \in [0,1] .
\]
The perturbation, given in \eqref{def:Phiappl}, is of the form required for Corollary~\ref{cor:dipole}, and its norm estimates in \eqref{normv} and~\eqref{v} verify that Assumption \ref{assumptionPhi} is satisfied. To simplify the norm estimates to a form useful for applying Corollary~\ref{cor:dipole}, for any choice of $a>0, \theta\in (0,1)$, we take $\alpha_*\geq \sqrt{2\ln2} $ so that there exists $C>0$ uniform in $L$ so that the family of interactions $\Phi^{(\alpha)}_x(n)$, $\alpha >\alpha_*$, satisfies
\begin{equation}\label{eq:bdorigPhi}
\Vert \Phi^{(\alpha)}_x(n)\Vert \leq Ce^{-2\alpha^2} e^{-an^\theta}, \mbox{ for all } n\geq 2, \alpha>\alpha_*.
\end{equation}
In the following proof, the factor $ e^{-2\alpha^2} $ hence always appears together with $ s $ (effectively as a reparametrization of this variable).

\begin{proof}[Completion of the proof of Theorem~\ref{thm:main}]
{\em Proof of Part (i).} Corollary~\ref{cor:dipole} applies with 
\begin{equation}\label{betaHPP1}
 \beta_L(\alpha)= 4\ell_L^2g_{\tilde{\Phi}}(\ell_L)+2\ell_Lg_{\tilde{\Phi}}(\ell_L-1)+2\sum_{n=3}^{\ell_L}(2n-1)\left(g_{\tilde{\Phi}}(n-1)+2 \sum_{k\geq n-2 } g_{\tilde\Phi}(k)\right) 
\end{equation}
and  a function $ g_{\tilde\Phi}$ that is of stretched exponential decay with power uniform in $L$, which retains the small factor in $\alpha$, i.e., the right-hand side of~\eqref{eq:bdorigPhi} (up to changed constants) also bounds $ g_{\tilde\Phi}(n) $ for all $ n \geq 2 $ and $ \alpha >\alpha_*$. 
Consequently, there are 
$a>0$, $0<\theta<1$, and $C_0< \infty $, independent of $\alpha,L$, such that for all $ \alpha >\alpha_*$: 
\begin{equation}\label{betaalpha}
 \beta(\alpha):=
 \sup_{\substack{L\in3\mathbb N\\L\geq12}}\beta_L(\alpha)
 \leq C_0 e^{-2\alpha^2} . 
\end{equation}
Now choose $\alpha_0\geq\alpha_*$
so that $C_0e^{-2\alpha_0^2}\leq19/20$.
Corollary~\ref{cor:dipole} then gives
$s_{1/10}^L=1 1$ for every $\alpha\geq\alpha_0$ and $L\geq 12$.
This then implies that the gap of $K_{\alpha,L}$ is bounded below by $1/10$, for all $\alpha>\alpha_0$ and $L\geq 12$. Comparing with \eqref{eq:intro-gap-comparison}, this implies part (i) of Theorem \ref{thm:main}:
\[
\ngap(\alpha,L)\geq\frac{\epsilon_\alpha}{20}
 =\frac45\alpha^2e^{-2\alpha^2}.
\]

{\em Proof of Part (ii).}
By part (i), for $\alpha\geq\alpha_0$, and $L\geq 12$, $[0,1]\ni s\mapsto H_L(s)$ is a curve of Hamiltonians with interactions of rapid decay with a gap lower bounded by $\gamma=1/10$. The spectral flow is then the desired family of quasi-local unitaries connecting the Tao-Thouless states to the $1/3$-filled ground states \cite{hastings:2005}\cite[Thm.~6.3]{nachtergaele:2019} and in the thermodynamic limit, we have Theorem \ref{thm:thermodynamiclimit}.


{\em Proof of Part (iii) of Theorem \ref{thm:main}}.
\textit{Lower bound.} On the subspace of particle number $N=M_L+\nu$, $\nu\in\mathbb{N}$, we have
\[
K_{\infty,L}  |_{\mathcal{H}_{L,M_L+\nu}}
\geq \sum_{x\in\Lambda_L}(n_{[x-1]}+n_{[x]}+n_{[x+1]}-\mathbf1) |_{\mathcal{H}_{L,M_L+\nu}} =3\nu.
\]
The form bound in Proposition \ref{prop:formbound} and Section \ref{sec:pseudopotentalapplication},including the fact that the spectral flow preserves particle number, then give that, in the  $ M_L+\nu $-sector, 
\[
E_0\left(K_{\alpha,L} |_{\mathcal{H}_{L,M_L+\nu}} \right)\geq (1-\beta_L(\alpha)) E_0\left(K_{\infty,L}|_{\mathcal{H}_{L,M_L+\nu}} \right)\geq (1-\beta_L(\alpha)) 3\nu
\]
Since $H_{\alpha,L}\geq T_{\alpha , L} \epsilon_\alpha /2 $ and $T_{\alpha,L}=K_{\alpha,L}+3\nu$  on $ \mathcal{H}_{L,M_L+\nu} $ by~\eqref{KalphaL}, these combine to produce
\[
E_0\left(H_{\alpha,L}|_{\mathcal{H}_{L,M_L+\nu}}\right)\geq \epsilon_\alpha {\left(1-\frac{\beta_L(\alpha)}{2}\right)} 3\nu \geq
\left(48-24C_0 e^{-2\alpha^2}\right)
 \alpha^2e^{-2\alpha^2}\nu .
\]

\textit{Upper bound.} Fix $1\leq \nu < L/6- 1$. We use a trial state which is a tensor product of a long  Laughlin state with a state that contains a suitable number of  `$10$' occupation patterns so that the total particle number is $M_L+\nu$. The Laughlin state is in the kernel
of its smaller-torus Hamiltonian $ H_{\alpha,3m} $ and so its energy contribution is small. The finite $1010\ldots10$ pattern  locally satisfies the eigenvalue  equation for  $K_{\infty,L}$ and this allows us to calculate its $H_{\alpha,L}$ local energy up to corrections that are small in $\alpha$.

More precisely, we set $m=M_L-2\nu+1$ and consider
\[
\ket{\psi^{\mathrm{trial}}}=\ket{\phi^{\mathrm{L}}_m} \otimes \ket{10}^{\otimes(3\nu-2)}\otimes \ket{1}
\]
with a (normalized) torus Laughlin state $\phi^{\mathrm{L}}_{m}=U_{3m}(1)\ket{010}^{\otimes m}\in \ker(H_{\alpha,3m})$ of particle number $m$. The unitary $ U_{3m}(1) $ is the quasi-local unitary constructed in part~(ii) for a torus of size $ 3m $. Note that the trial state is then defined on length $L$ and has particle number $N=M_L+\nu$. We  then calculate 
\begin{align*}
    \langle \psi^{\mathrm{trial}}, H_{\alpha,L}\psi^{\mathrm{trial}}\rangle= \epsilon_\alpha \sum_{x\in \Lambda_L} \left(\Vert B_{\alpha, x}^{(L)} \psi^{\mathrm{trial}}\Vert^2 +w_\alpha\Vert B_{\alpha, x+1/2}^{(L)} \psi^{\mathrm{trial}}\Vert^2  \right).
\end{align*}
We write $s$ for either $x$ or $x+1/2$ and will first show that the $s$ in the support of $\phi_m^L$ produce negligible energy. For this we recall that $B_{\alpha, s}^{(3m)} \phi_m^L=0$ by definition of $\phi_m^L$. Thus, we get
\begin{align*}
    \sum_{s\in (1, 3m)\cap \frac{1}{2}\mathbb{Z}} \Vert B_{\alpha, s}^{(L)} \psi^\mathrm{trial} \Vert^2 &= \sum_{s\in (1, 3m)\cap \frac{1}{2}\mathbb{Z}} \Vert \big(B_{\alpha, s}^{(L)}-(B_{\alpha, s}^{(3m)}\otimes \mathbb{1}_{\Lambda_L \setminus [1,3m]}) \big)\psi^\mathrm{trial} \Vert^2 \\
    &\leq 4 \sum_{s\in (1, 3m) \cap \frac{1}{2}\mathbb{Z}} \Big( \sum_{\substack{j\in \mathbb{N}_s \\
    j\geq \min\{ s, 3m+1-s\}}} f_\alpha(j) \Big)^2 
    \leq C e^{-4\alpha^2}.
\end{align*}
Here we have used that on the support of $\phi_m^L$ the terms of $B_{\alpha,s}^{(L)}$ and $B_{\alpha, s}^{(3m)}$ coincide.

To deal with the $s$ that are outside of the support of $\phi_m^L$ and away from the boundary of the support, we first consider $s$ half-integer. We have $c_j c_k \psi^\mathrm{trial}=0$ for $j,k\in [3m+1, L]$ and $j-k$ odd as all the occupied orbitals in $\ket{10}^{\otimes(3\nu-2)}\otimes \ket{1}$ have even distance. Thus,
\begin{align*}
    \sum_{s=3m+1}^{L-1} \Vert B_{\alpha,s+1/2}^{(L)} \psi^\mathrm{trial} \Vert^2 
    \leq \sum_{s=3m+1}^{L-1} \left(\sum_{j\geq \min \{s-3m, L-s\}} f_\alpha(j+1/2)  \right)^2
    \leq C \nu e^{-4\alpha^2}.
\end{align*}
Next we deal with the $s$ that are half-integers and  at the boundary of the support of $\phi_m^L$. Namely, at $s=3m+1/2,L+1/2$ the leading terms are $c_{3m}c_{3m+1}$ and $c_Lc_1$, respectively. Both the orbitals $3m+1$ and $L$ are occupied. Since $\sum_{j\geq 1} f_\alpha(j+\tfrac12)\leq Ce^{-2\alpha^2}$,
\begin{align*}
\sum_{s\in\{3m,L\}} \Vert B_{\alpha,s+1/2}^{(L)}\psi^\mathrm{trial}\Vert^2
 \leq 2\Vert n_{3m}\phi_m^\mathrm{L}\Vert^2+2\Vert n_1\phi_m^\mathrm{L}\Vert^2
      +Ce^{-4\alpha^2}.
\end{align*}
The remaining integer values of $s$ run from $3m$ to $L+1\equiv 1\pmod L$.
With 
\[\Vert B_{\alpha,s}^{(L)}\psi^\mathrm{trial}\Vert
\leq \Vert n_{[s-1]}n_{[s+1]}\psi^\mathrm{trial}\Vert+Ce^{-2\alpha^2}\] 
we get
\begin{align*}
    \sum_{s=3m}^{L+1} \Vert B_{\alpha, s}^{(L)} \psi^\mathrm{trial} \Vert^2 &\leq \sum_{s=3m}^{L+1} \Vert n_{[s-1]} n_{[s+1]} \psi^\mathrm{trial} \Vert^2+ C\nu e^{-2\alpha^2} \\
    &= 3\nu -2 + \Vert n_{3m-1} \phi_m^L \Vert^2 + \Vert n_2 \phi_m^L\Vert^2+ C\nu e^{-2\alpha^2}
    \leq 3\nu + C\nu e^{-2\alpha^2}.
\end{align*}
As explained after \eqref{s_linear}, the operator $\alpha_s-\mathbb{1}$ is Lipschitz in $s$ uniformly in $L$. Furthermore, $n_j \vert 010\rangle^{\otimes m}=0$ for $j\in \{1, 3m\}$. Thus, we get for $j\in \{1, 3m\}$
\begin{align*}
    \Vert n_j \phi_m^L \Vert = \Vert (\alpha_{1}-\mathbb{1})(n_j) \vert 010\rangle^{\otimes m} \Vert
    \leq Ce^{-2\alpha^2}.
\end{align*}
Combining all of the above, using $w_\alpha e^{-4\alpha^2}=\frac{1}{4}e^{-5\alpha^2/2}$, and applying the variational principle we get
\begin{align*}
    E_{\alpha,L}(M_L+\nu)
 \leq\epsilon_\alpha \nu \left(3 + Ce^{-2\alpha^2} + C w_\alpha e^{-4\alpha^2}\right)
 \leq (48 + Ce^{-2\alpha^2}) \alpha^2 e^{-2\alpha^2} \nu .
\end{align*}
\end{proof}

We note that no explicit numerical value of $ \alpha_0 $ is claimed. Due to the large number of stages leading to the estimate for $\beta_L$, uniformly in $L$, determining the correct order of magnitude of the necessary $\alpha_0$ is near impossible. We gave the task to Claude Opus, which claimed $\alpha_0 = 10$ should be sufficient.

\section*{Acknowledgments}
ML, BN, SW, and AY thank the American Institute of Mathematics (AIM) which hosted them  in September 2024 and March 2026 through its \textit{SQuaRE} program, providing valuable opportunities to work together on this problem. They also gratefully acknowledge the support and hospitality of the Isaac Newton Institute (INI) at the University of Cambridge during the programme \textit{Mathematics of many-body entanglement} held from 1 September 2026 to 18 December 2026. This work was partially supported by EPSRC grant EP/Z000580/1 and by a grant from the Simons Foundation, Award SFI-MPS-T-Institutes-00006117 (BN). AY was supported by a Heilbronn Fellowship during her stay at the INI.

We also acknowledge support by the Deutsche Forschungsgemeinschaft (DFG, German Research Foundation) through the grants TRR 352 – Project-ID 470903074 (ML, SW), EXC--2111--390814868 (SW) and FOR 5413 – Project-ID 465199066 (ML), as well as by the European Union through ERC Starting Grant MathQuantProp, Grant Agreement 101163620 (ML).\footnote{Views and opinions expressed are however those of the authors only and do not necessarily
	reflect those of the European Union or the European Research Council Executive Agency. Neither
	the European Union nor the granting authority can be held responsible for them.} 
This work was supported in part by the National Science Foundation under grant DMS-2510824 (BN) and DMS-2607091 (AY) as well as the Simons Foundation under grant SFI-MPS-TSM-00025204 (AY).

\section*{AI declaration}
The authors acknowledge the use of Large Language Models (ChatGPT and Claude Opus). The authors explored the possibility of a stability argument specifically for the neutral gap to avoid issues of large ground state degeneracy. The important insight to center this stability argument around the auxiliary Hamiltonian was found by ChatGPT 5.6 Sol on August 6, 2026. The overall stability argument was substantially simplified by extensive human input. The authors take full responsibility for the final manuscript in its entirety. 

\bibliographystyle{amsplain}
\bibliography{references}

\end{document}